\pdfoutput=1
\documentclass{article}

\usepackage{resources/spml_style}

\usepackage[utf8]{inputenc}
\usepackage[T1]{fontenc}
\usepackage{url}
\usepackage{booktabs}
\usepackage{makecell}
\usepackage{amsfonts}
\usepackage{amsmath}
\usepackage{amssymb}
\usepackage{nicefrac}
\usepackage{microtype}
\usepackage{xcolor}
\usepackage{graphicx}
\usepackage{wrapfig}
\usepackage{enumitem}
\usepackage{fontawesome5}

\usepackage{xspace}
\usepackage{bm}
\usepackage{needspace}

\newcommand{\fone}{F$_1$-ATPase\xspace}
\newcommand{\talkfold}{\textsc{TalkFold}\xspace}
\newcommand{\confornet}{\textsc{ConforNet}\xspace}
\newcommand{\molone}{\textsc{Mol-1}\xspace}
\newcommand{\boltztwo}{\textsc{Boltz-2}\xspace}
\newcommand{\ofthree}{\textsc{OpenFold3}\xspace}
\newcommand{\esmfoldtwo}{\textsc{ESMFold2}\xspace}
\newcommand{\foldbench}{\textsc{FoldBench}\xspace}

\definecolor{promptrule}{HTML}{222222}
\definecolor{promptmid}{HTML}{B5BAC0}
\definecolor{promptvar}{HTML}{1F4E79}
\definecolor{rowhl}{gray}{0.94}
\newcommand{\tabletextfont}{\fontsize{8.0}{9.6}\selectfont}
\newcommand{\tablefont}{\fontsize{7.2}{8.6}\selectfont}
\newcommand{\tablecompactfont}{\fontsize{6.8}{8.2}\selectfont}
\newcommand{\fbcell}[2]{#1\,{\fontsize{5.4}{6.2}\selectfont #2}}
\newcommand{\fbbase}[1]{#1}
\newcommand{\twoline}[2]{\begin{tabular}{@{}c@{}}#1\\[-1.0pt]{\fontsize{5.8}{6.8}\selectfont #2}\end{tabular}}

\newtcolorbox{promptbox}[2][]{
  enhanced,
  breakable,
  arc=0pt,
  outer arc=0pt,
  colback=white,
  colbacktitle=white,
  coltitle=promptrule,
  colframe=promptrule,
  boxrule=0pt,
  toprule=0.8pt,
  bottomrule=0.8pt,
  leftrule=0pt,
  rightrule=0pt,
  titlerule=0.4pt,
  titlerule style={promptmid},
  toprule at break=0pt,
  bottomrule at break=0pt,
  pad at break=4pt,
  extras first={borderline south={0.4pt}{0pt}{promptmid}},
  extras middle={borderline north={0.4pt}{0pt}{promptmid}, borderline south={0.4pt}{0pt}{promptmid}},
  extras last={borderline north={0.4pt}{0pt}{promptmid}},
  fonttitle=\bfseries\small,
  fontupper=\footnotesize\raggedright,
  fontlower=\footnotesize\raggedright,
  left=2pt, right=2pt, top=5pt, bottom=5pt,
  toptitle=4pt, bottomtitle=3pt,
  before skip=8pt, after skip=8pt,
  segmentation style={draw=promptmid, dashed, line width=0.45pt},
  title={#2},
  #1
}
\newcommand{\pvar}[1]{\textcolor{promptvar}{\texttt{\{#1\}}}}

\makeatletter
\def\fps@figure{!t}
\def\fps@table{!t}
\makeatother
\crefname{figure}{Fig.}{Figs.}
\Crefname{figure}{Fig.}{Figs.}
\newcommand{\panelref}[2]{\hyperref[#1]{Fig.~\ref*{#1}\MakeUppercase{#2}}}
\definecolor{panelpaper}{HTML}{F7F8F9}
\definecolor{panelkey}{HTML}{CDD2D7}
\definecolor{paneltext}{HTML}{42484E}

\title{TalkFold: Steering Pretrained Co-folding Models with Frontier Language Models}

\author{Taewon Kim}
\author{Hyosoon Jang}
\author{Sungsoo Ahn}
\affiliation{KAIST}
\metadata{\texttt{\{\href{mailto:maxkim139@kaist.ac.kr}{maxkim139}, \href{mailto:hyosoon.jang@kaist.ac.kr}{hyosoon.jang}, \href{mailto:sungsoo.ahn@kaist.ac.kr}{sungsoo.ahn}\}@kaist.ac.kr}}
\metadata{\href{https://github.com/holymollyhao/talkfold}{\faGithub\hspace{0.35em}\texttt{https://github.com/holymollyhao/talkfold}}}

\titleabstract{Co-folding models accurately predict biomolecular complexes, yet steering them requires residue-indexed restraints or task-specific training. We introduce \talkfold, allowing frontier large language models (LLMs) to control pretrained predictors from natural language without training. An LLM inspects an initial predicted structure and its pairwise distance distribution (distogram) to ground prompts into distance clauses. We update the predictor's pair representations through its frozen distogram head to satisfy these clauses and regenerate structures. Across pairwise-trunk architectures, \talkfold outperforms supervised adapters on monomers and enables bidirectional multi-chain switching and continuous geometric control, while matching trained binding-site conditioning. Overall, \talkfold provides a general control interface that scales with LLM capability and test-time reasoning.}

\begin{document}

\raggedbottom
\setcounter{topnumber}{1}
\maketitle
\begin{figure}[!ht]
\centering
\includegraphics[width=\linewidth]{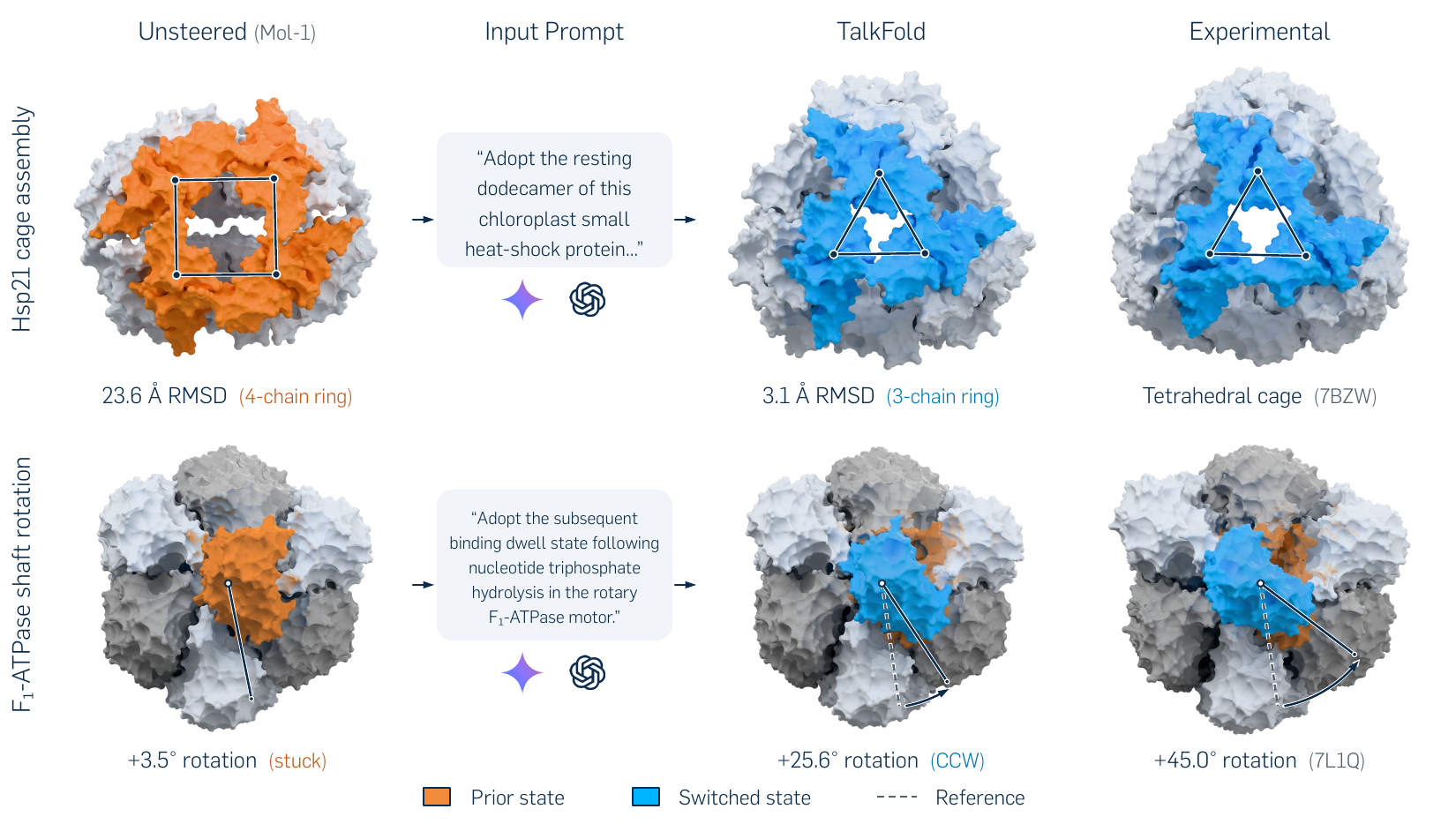}
\caption{\textbf{Natural-language steering of co-folding models with \talkfold.}
Steering quaternary cage assembly \citep{yu2021hsp21} and rotary motor dwell switching \citep{sobti2021six} on frozen \molone without training.}
\label{fig:abstract}
\end{figure}

\section{Introduction}
\label{sec:intro}

Co-folding models jointly predict all-atom structures of biomolecular complexes \citep{abramson2024af3}. Pairwise-trunk architectures share a common pipeline: a trunk builds pair representations that feed both a diffusion module and a distance-distribution (distogram) head. Extending restraint-guided folding \citep{stahl2023alphalink}, several co-folding models accept binding-site or contact restraints via specialized input channels, steering potentials, or explicit distance optimization \citep{boitreaud2024chai1,passaro2025boltz2,molence2026mol1,mirabello2026restrain}. However, these mechanisms require explicit residue indices or distance bounds.

\begin{figure}[t]
\centering
\includegraphics[width=\linewidth,trim=11.9bp 10.0bp 11.1bp 11.0bp,clip]{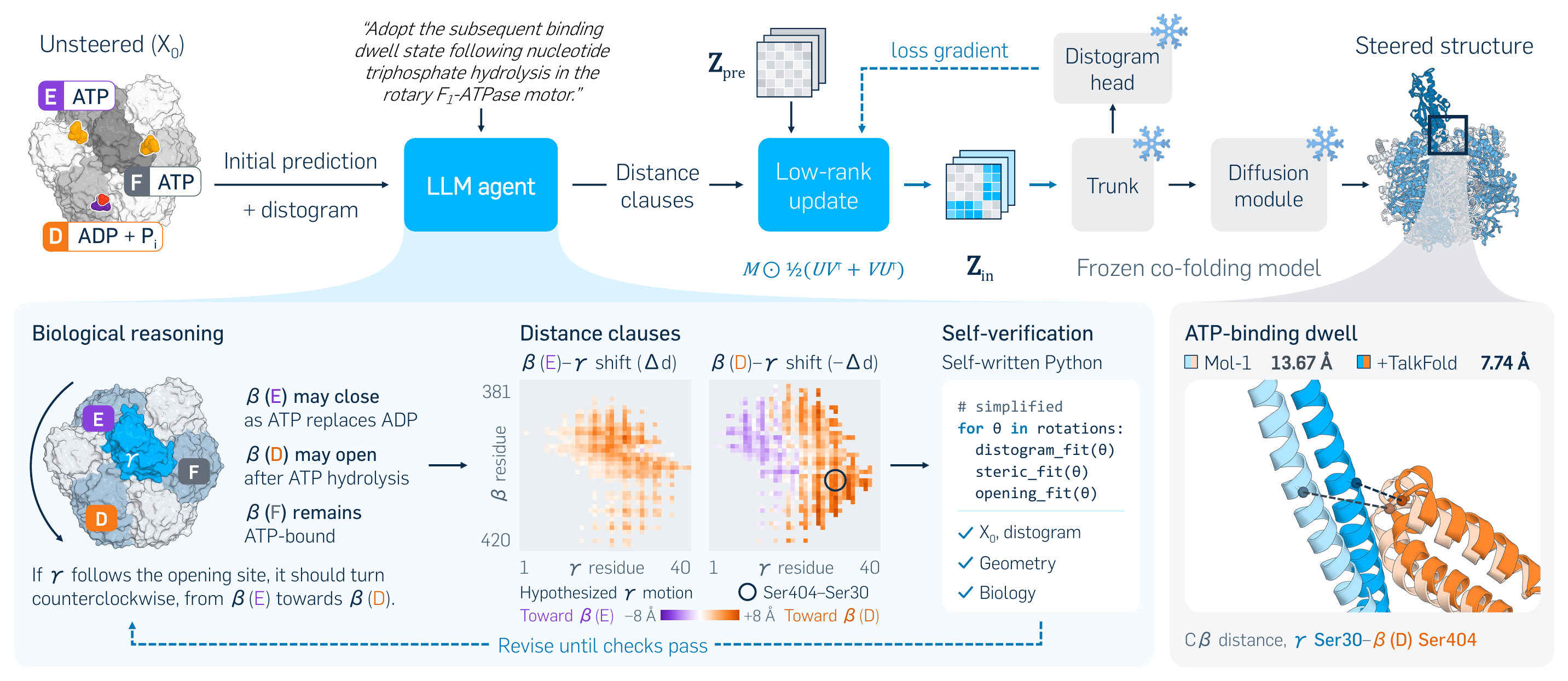}
\caption{\textbf{Pipeline overview of \talkfold.}
Given sequences and a prompt, an LLM inspects an initial prediction and its pairwise distance distribution (distogram) in an isolated Python workspace to emit self-verified distance clauses. Optimizing a localized update to the pair representations entering the final trunk pass steers regenerated 3D structures while keeping all model weights fixed.}
\label{fig:overview}
\end{figure}

Yet biological knowledge is often too implicit for these mechanisms. Activation of a G protein-coupled receptor (GPCR), for example, involves an outward swing of the intracellular end of transmembrane helix~6 (TM6) \citep{hauser2021gpcr}. Without explicit guidance, structure predictors frequently miss alternative conformations underrepresented in training \citep{schafer2025foldswitch}. Even when a co-folding model places an agonist accurately, it can leave the receptor inactive \citep{obendorf2026benchmarking}. Existing steering methods leave this gap open. Training-free multiple-sequence-alignment (MSA) perturbations and untargeted diffusion steering sample alternative states with little semantic control \citep{delalamo2022sampling,wayment2024afcluster,richman2025conformix}. Meanwhile, generative emulators require retraining on simulation data \citep{lewis2025bioemu}, and supervised latent adapters (\confornet) require labeled state exemplars \citep{lee2026confornets}.

Frontier large language models (LLMs) directly bridge this gap through complementary strengths. Modern LLMs combine broad structural-biology knowledge with iterative Python geometry analysis to translate conceptual descriptions into residue-level constraints \citep{openai2026protein}. Yet standalone LLMs still lag behind specialized predictors at global fold generation from sequence alone \citep{openai2026protein,zheng2026dream}. This complementarity motivates pairing the two: the LLM specifies partial geometric intent while the co-folding model resolves the full all-atom structure. Existing agentic workflows, however, treat co-folding models as black-box tools, limiting control to fixed external inputs rather than direct steering \citep{swanson2025virtuallab,anthropic2026binder}. Moving from black-box tools to white-box control, we ask:

\begin{center}
\noindent\fcolorbox{black}{gray!15}{
\parbox{0.92\linewidth}{
\vspace{0.3em}
\centering
\textit{Can a frontier LLM directly steer a pretrained co-folding model through its pair representations without training?}
\vspace{0.3em}
}}
\end{center}

To this end, we introduce \talkfold, which lets a frontier LLM directly steer pretrained co-folding models from natural language. For example, \talkfold guides quaternary assembly of the tetrahedral Hsp21 protein cage and switches the rotary \fone\ motor between catalytic and ATP-binding dwells (\Cref{fig:abstract}). Internally, the LLM inspects the initial predicted structure and its distogram, grounding the goal into self-verified distance clauses over residue or atom pairs. We optimize these clauses via a localized update to the pair representations through the frozen distogram head and trunk, leaving all model weights fixed (\Cref{fig:overview}). Distograms are invariant to global rotations and translations, share identical physical meaning across architectures, and operate directly on the pair representations that condition structure generation. \talkfold therefore requires no retraining, no native restraint channels, and no target-state exemplars. Decoupling reasoning from structure generation also lets users upgrade either model independently at test time.

\Needspace{6\baselineskip}
We evaluate \talkfold across four co-folding models: \molone, \boltztwo, \ofthree, and \esmfoldtwo. We test conformational steering on monomer families \citep{lee2026confornets} and curated heterogeneous multi-chain assemblies, alongside partial binding-site prediction on \foldbench \citep{foldbench2025}. We also test continuous control, LLM and reasoning scaling, and few-shot prompting on frozen \molone. Across these benchmarks, we show that
\begin{itemize}[leftmargin=1.4em,itemsep=2pt,topsep=3pt,parsep=0pt]
    \item From natural-language prompts alone, \talkfold outperforms supervised adapters on monomer conformations, enables bidirectional multi-chain switching, and supports fine-grained continuous geometric control without training.
    \item Through the same distogram interface, \talkfold matches trained binding-site conditioning under partial restraints and transfers directly to models without native restraint channels.
    \item Because reasoning remains decoupled from structure generation, stronger LLMs, more test-time reasoning, and in-context exemplars improve frozen predictors without retraining.
\end{itemize}

\Needspace{8\baselineskip}
\section{Results}
\label{sec:results}

We evaluate how \talkfold steers pretrained co-folding models across diverse tasks without training. We first test zero-shot monomer conformational steering from bare state-name prompts (\Cref{sec:state}) and bidirectional switching across heterogeneous multi-chain assemblies (\Cref{sec:complex}). We then evaluate complex prediction from partial binding-site constraints (\Cref{sec:binding}) and demonstrate fine-grained steerability and test-time scaling (\Cref{sec:ablation}).

\subsection{Conformational control from state-name prompts}
\label{sec:state}

We first test whether bare state-name prompts---without residue indices, mechanism hints, or exemplars---steer monomers across \molone \citep{molence2026mol1}, \boltztwo \citep{passaro2025boltz2}, \ofthree \citep{openfold3}, and \esmfoldtwo \citep{esmfold2}. Across active GPCRs, inactive Asp--Phe--Gly (DFG)-out kinases, and outward-open transporters from \citet{lee2026confornets}, each family uses one prompt such as \emph{``Adopt the active GPCR conformation''}. We compare against the supervised pair-representation adapter \confornet alongside training-free centroid-template conditioning and \textsc{ConforMix} \citep{richman2025conformix}. Across $25$ confidence-ranked samples, we evaluate $\mathrm{success@5}$ and Top-1 under nested strict and relaxed criteria. Prompts, metrics, and full breakdowns appear in \Cref{app:data-state,app:metrics-state,app:results-state}.
\begin{figure}[t]
\begingroup
\sbox0{\includegraphics[width=.735\linewidth]{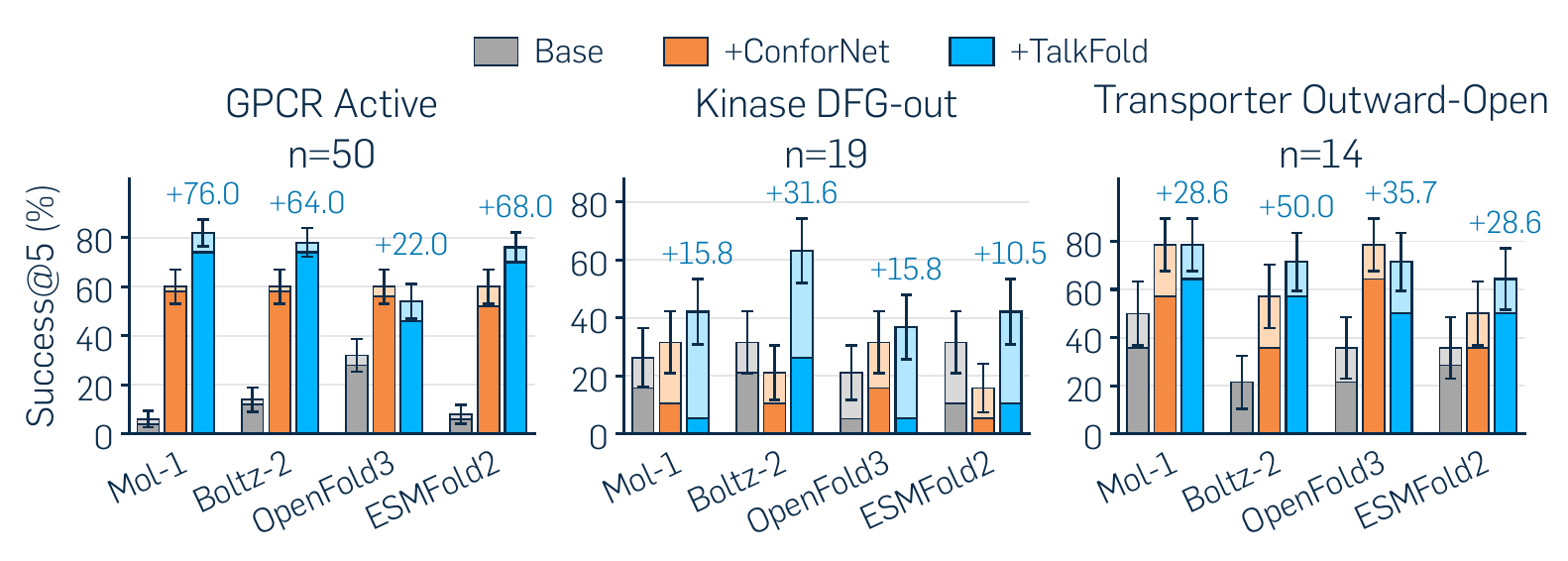}}%
\sbox2{\includegraphics[height=\ht0]{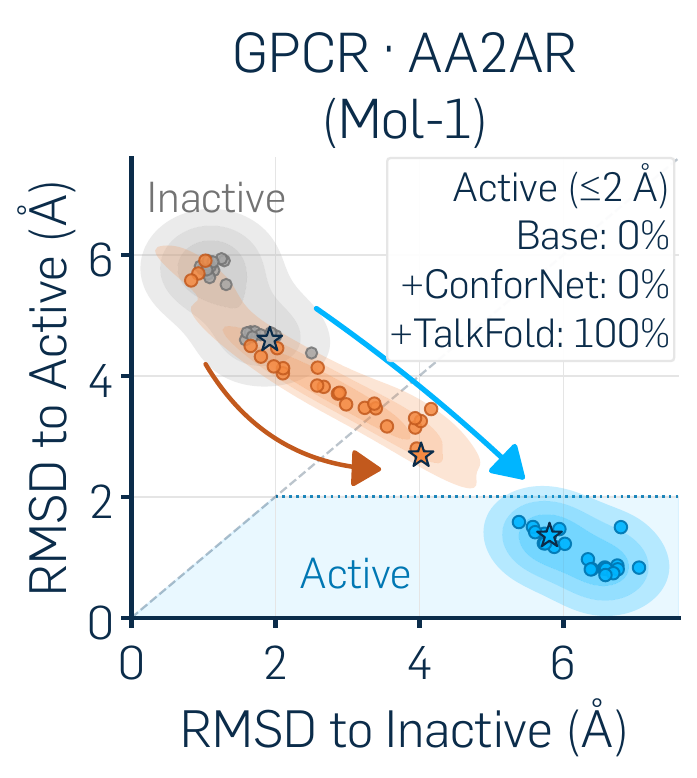}}%
\centering
\begin{minipage}[t]{\wd0}
  \raggedright{\sffamily\small\textbf{A}}\\[1.5pt]
  \usebox0
\end{minipage}\hfill
\begin{minipage}[t]{\wd2}
  \raggedright{\sffamily\small\textbf{B}}\\[1.5pt]
  \usebox2
\end{minipage}
\endgroup
\caption{\textbf{Monomer conformational control from state-name prompts.}
\textbf{(A)} Monomer $\mathrm{success@5}$ across $25$ samples. Dark and light segments denote strict ($\le 2$\,\AA{}) and relaxed cutoffs; error bars show binomial $\pm$\,s.e.\ and numbers above bars show percentage-point gains over Base on relaxed totals.
\textbf{(B)} AA2AR TM6 RMSD across $25$ samples per method; stars mark Top-1 predictions.}
\label{fig:states}
\end{figure}

\paragraph{Training-free LLM reasoning outperforms supervised adapters.}
Without training, hints, or exemplars, \talkfold raises relaxed $\mathrm{success@5}$ over unsteered baselines across every model and family (\panelref{fig:states}{a}). It outperforms prior training-free baselines and surpasses supervised \confornet across most settings, with its largest gains on GPCRs and transporters. This advantage carries over to strict Top-1 accuracy, where \talkfold matches or surpasses \confornet across nearly all model--family pairs (\Cref{app:results-state}). On kinases, steering reliably targets the catalytic DFG motif to improve relaxed recovery, while strict full-loop accuracy remains low across all methods.

\paragraph{Conformational steering capability.}
Per-sample distributions on the adenosine $\mathrm{A}_{2\mathrm{A}}$ receptor (AA2AR) show that steering shifts the entire ensemble rather than producing isolated outliers (\panelref{fig:states}{b}). Unsteered \molone collapses into the inactive basin, while \confornet spreads samples across intermediates without reaching the active state. In contrast, \talkfold concentrates every generated sample inside a compact active cluster.

\paragraph{Effect of adding functional context.}
Adding family-level mechanism descriptions produces minimal change in pooled accuracy across the four models and slightly reduces reasoning accuracy on every backbone (\Cref{app:results-state}). Even from the state name alone, the LLM autonomously identifies the governing structural motifs. Still, functional hints show a modest backbone-dependent trade-off. They aid lower-realization \ofthree on $\mathrm{success@5}$ and kinase recovery. Conversely, omitting explicit loop hints reduces kinase clause counts and matches or improves relaxed kinase recovery on stronger-realization backbones.

\subsection{Multi-chain conformational switching}
\label{sec:complex}

Unlike family-specific monomer adapters, steering heterogeneous multi-chain assemblies requires control across distinct folds without a shared training set. We curate $21$ multi-chain complexes spanning membrane transport, soluble enzymes and chaperones, and molecular motors. We evaluate prompt-driven switching on frozen \molone across these assemblies. To prevent ligand composition from revealing the target state, both directions share identical sequences and matched co-bound ligands, varying only a short state-description prompt. For example, one prompt for the homodimeric lipid flippase PaMsbA reads: \emph{``Adopt the outward-occluded conformation of the homodimeric lipid A ABC flippase''}. Curation gates, evaluation criteria, and full breakdowns appear in \Cref{app:data-complex,app:metrics-complex,app:results-complex}.
\begin{figure}[t]
\begingroup
\sbox4{\includegraphics[width=.735\linewidth]{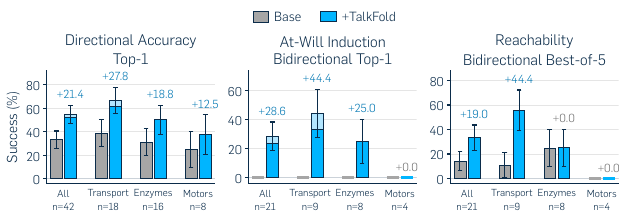}}%
\sbox6{\includegraphics[height=\ht4]{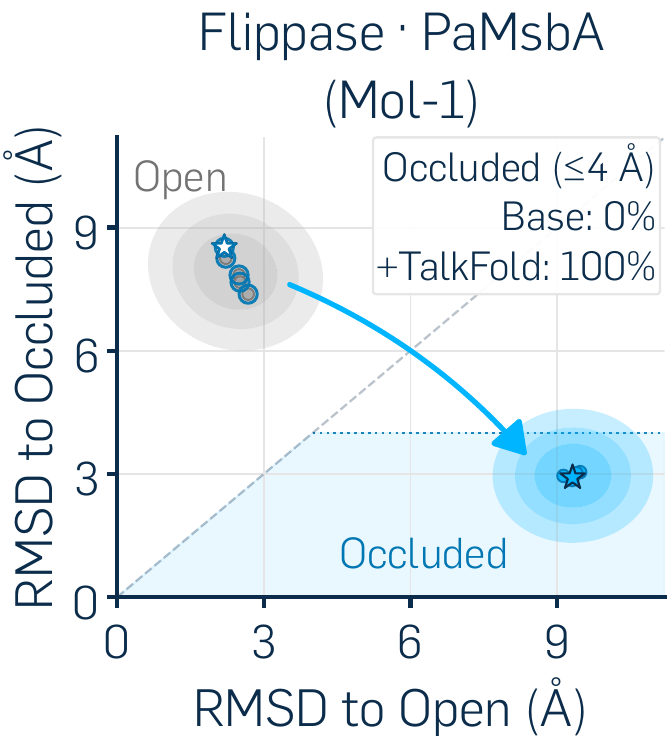}}%
\centering
\begin{minipage}[t]{\wd4}
  \raggedright{\sffamily\small\textbf{A}}\\[1.5pt]
  \usebox4
\end{minipage}\hfill
\begin{minipage}[t]{\wd6}
  \raggedright{\sffamily\small\textbf{B}}\\[1.5pt]
  \usebox6
\end{minipage}
\endgroup
\caption{\textbf{Multi-chain conformational switching on \molone.}
\textbf{(A)} Switching accuracy under strict ($\le 4$\,\AA{}, dark) and relaxed (light) global $\mathrm{C}_\alpha$ RMSD cutoffs; error bars show binomial $\pm$\,s.e.\ and numbers above bars show percentage-point gains over Base on relaxed totals.
\textbf{(B)} PaMsbA mobile-residue RMSD across unsteered Base (gray circles; $5$ samples) and \talkfold under open-state (open blue rings) and occluded-state (filled blue circles) prompts; stars mark Top-1 predictions.}
\label{fig:multichain_quant}
\end{figure}

\begin{figure}[t]
\centering
\includegraphics[width=\linewidth]{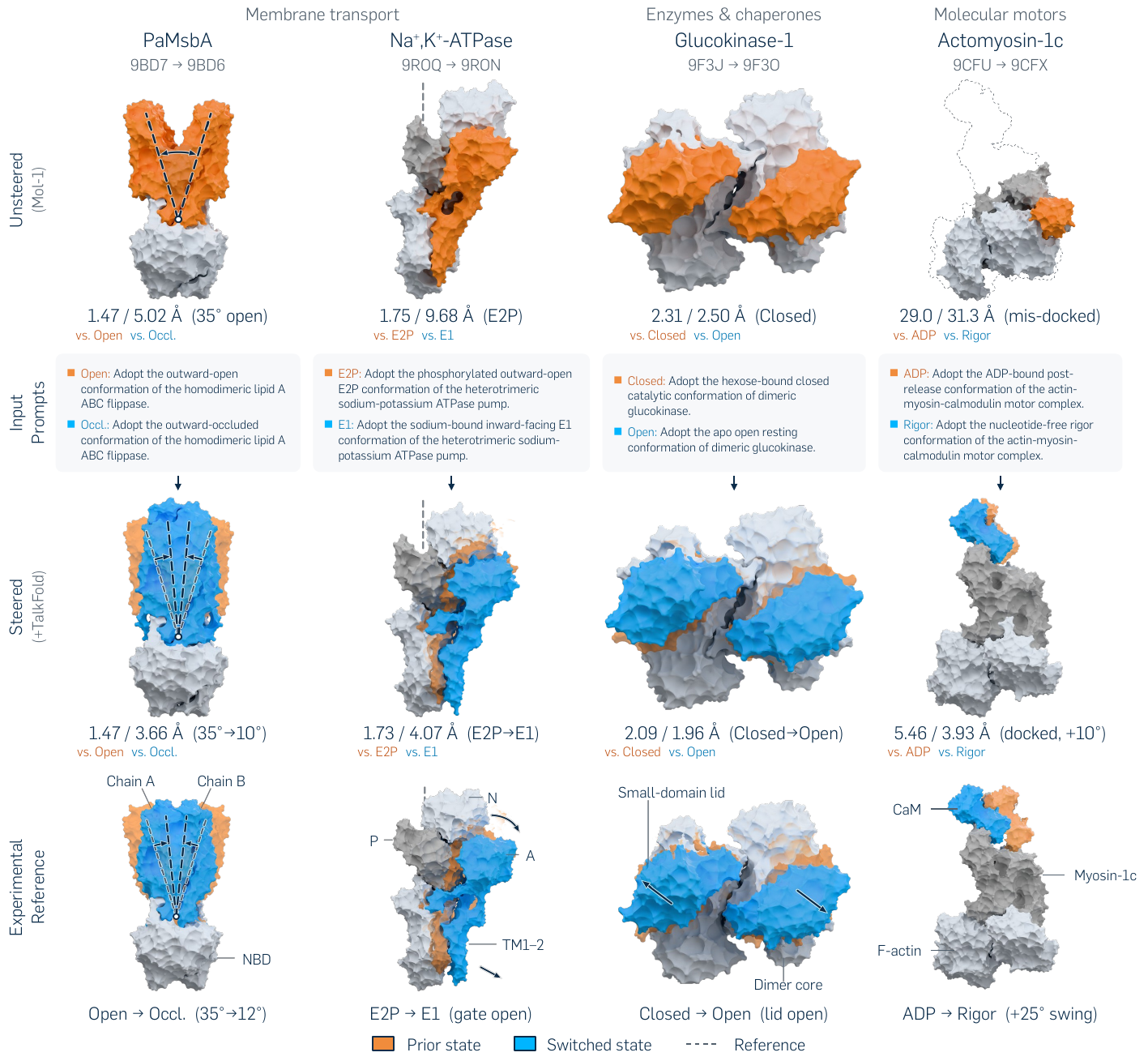}
\caption{\textbf{Bidirectional switching of multi-chain complexes.}
Paired values report global $\mathrm{C}_\alpha$ RMSD (\AA) of the unsteered Top-1 prediction to both target conformations (top row) and of the two prompt-steered Top-1 predictions to their respective targets (third row).}
\label{fig:multichain}
\end{figure}

\paragraph{Bidirectional switching from state-description prompts.}
We evaluate directional Top-1 accuracy ($42$ prompts) alongside bidirectional recovery of both states at Top-1 and best-of-five ($21$ pairs). Under identical inputs, unsteered \molone cannot produce two distinct Top-1 states. Varying only the prompt improves directional accuracy across every class, preserves every baseline pass, and enables bidirectional switching (\panelref{fig:multichain_quant}{a}). On PaMsbA, steering separates the mobile-residue ensembles into distinct open and occluded clusters (\panelref{fig:multichain_quant}{b}), reflecting coordinated gate and domain rearrangements seen across diverse assemblies (\Cref{fig:multichain}). Still, under a stricter contact-gated criterion, fine-grained interface contact rearrangement remains limited (\Cref{app:results-complex}).

\paragraph{Directional rescue and bidirectional limits on molecular motors.}
Molecular motors expose the boundary of single-pass distogram steering. Without guidance, \molone either collapses onto one state or severely mis-docks multi-chain assemblies, as in actomyosin-1c (\Cref{fig:multichain}, \Cref{app:results-complex}). Across three of the four motors, \talkfold rescues docking or drives the intended motion, improving directional accuracy (\panelref{fig:multichain_quant}{a}). Yet no motor switches bidirectionally, even though six of eight states reach within $4.3$\,\AA{} best-of-five RMSD, narrowly missing strict criteria (\Cref{app:results-complex}).

\subsection{Structure prediction from partial binding-site constraints}
\label{sec:binding}

Beyond conformational switching, we test whether an LLM steering through the same distogram interface can match trained constraint conditioning and transfer to architectures without restraint channels. We evaluate \foldbench \citep{foldbench2025} antibody--antigen (FB-AbAg), protein--protein (FB-PP), and protein--ligand (FB-PL) complexes across \molone, \boltztwo, \ofthree, and \esmfoldtwo. Each target supplies a sparse subset of one-sided binding-site residues alongside non-binding surface exclusions. We compare against unsteered models and native conditioning (\texttt{+Constraint}), using \molone's constraint input channels and \boltztwo's pocket conditioning with steering potentials. Benchmark construction, evaluation metrics, and full breakdowns appear in \Cref{app:data-binding,app:metrics-binding,app:results-binding}.
\begin{figure}[t]
\begingroup
\sbox0{\includegraphics[width=.705\linewidth]{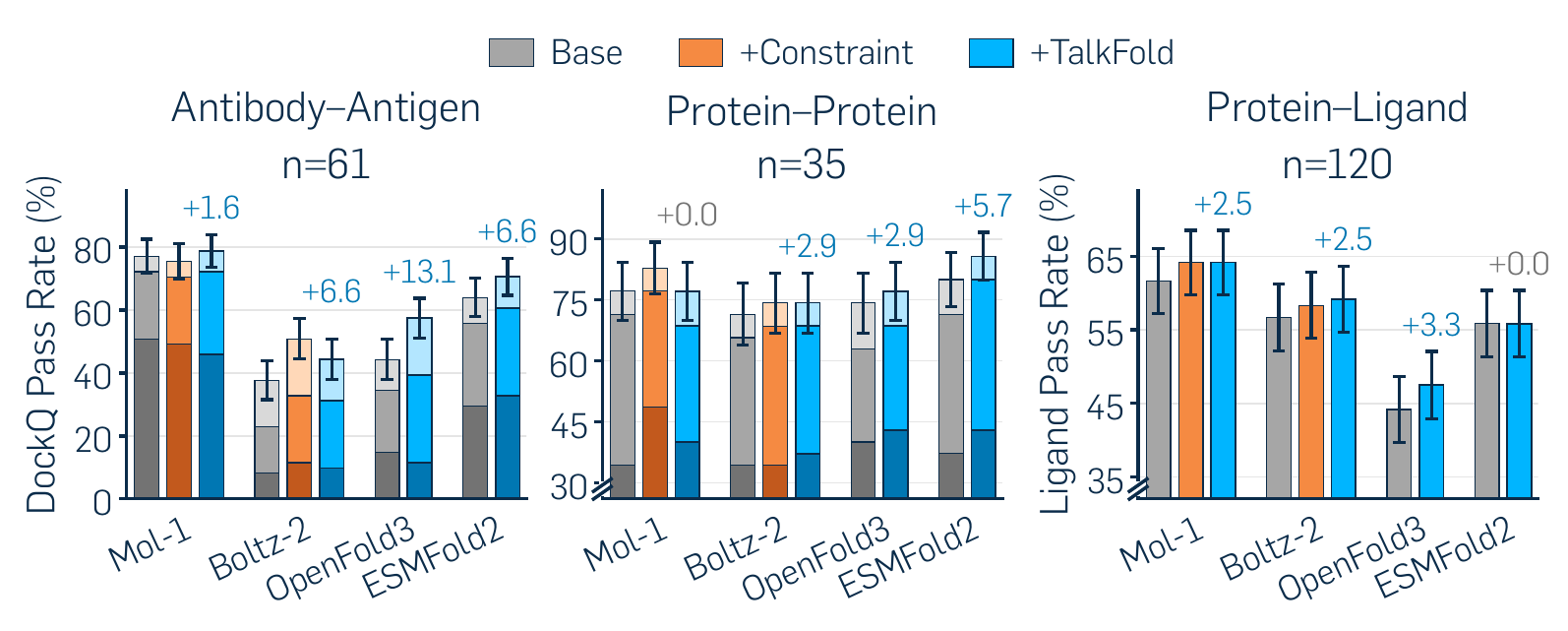}}%
\sbox2{\includegraphics[height=\ht0]{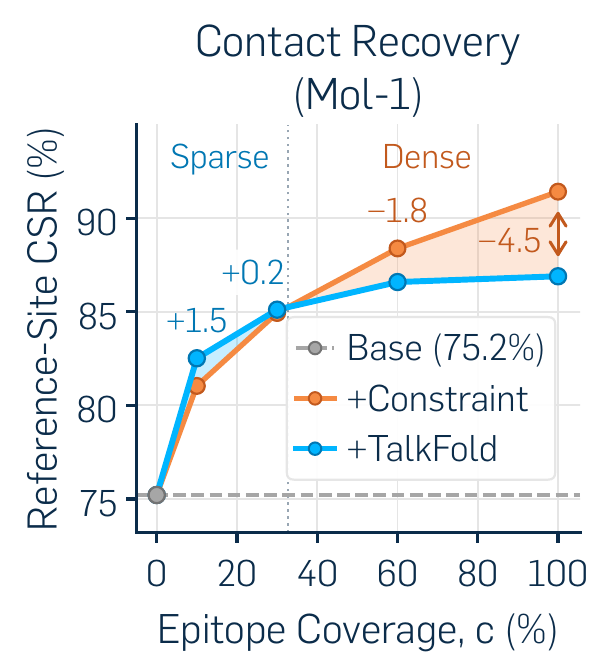}}%
\centering
\begin{minipage}[t]{\wd0}
  \raggedright{\sffamily\small\textbf{A}}\\[1.5pt]
  \usebox0
\end{minipage}\hfill
\begin{minipage}[t]{\wd2}
  \raggedright{\sffamily\small\textbf{B}}\\[1.5pt]
  \usebox2
\end{minipage}
\endgroup
\caption{\textbf{Structure prediction from partial binding-site constraints.}
\textbf{(A)} \foldbench Top-1 pass rates across $25$ samples (broken y-axes on Protein--Protein and Protein--Ligand). Dark-to-light segments denote $\mathrm{DockQ}\ge 0.80$, $\ge 0.49$, and $\ge 0.23$ for proteins; ligand pass requires $\mathrm{RMSD}<2$\,\AA{} and $\mathrm{lDDT\text{-}PLI}>0.80$; error bars show binomial $\pm$\,s.e.; bar labels show percentage-point gains over Base.
\textbf{(B)} Top-1 full-site contact recovery ($\le 4.5$\,\AA{}) across $25$ samples over epitope coverage on Antibody--Antigen ($n=60$); callouts show percentage-point gaps vs.\ \texttt{+Constraint}.}
\label{fig:binding}
\end{figure}

\paragraph{Training-free, model-agnostic gains.}
Using highest-confidence (Top-1) selection across $25$ samples, \talkfold consistently improves or matches unsteered predictions across all four backbones and interaction types (\panelref{fig:binding}{a}). Gains are largest on antibody--antigen interfaces, where steering surpasses trained constraint conditioning on \molone while preserving nearly all unsteered successes (\Cref{app:results-binding}). Across protein--protein and ligand-binding tasks, it remains competitive with native conditioning without task-specific training. Because architectures share pairwise distograms, this interface transfers directly to models without restraint channels.

\paragraph{Sparse-to-dense conditioning.}
To test how guidance density affects steering, we sweep epitope coverage from sparse to complete across $60$ antibody--antigen complexes on \molone and measure full-site contact recovery. At low coverage, native constraint channels pair sparse antigen anchors with the full antibody chain, allowing poses away from the antibody binding loops. Rather than hardcoding domain heuristics, \talkfold lets the LLM inspect each initial prediction and decide where and whether to intervene. Accordingly, the LLM targets antibody binding loops and often abstains on well-placed initial interfaces. This recovers more full-site contacts than native conditioning at sparse coverage (\panelref{fig:binding}{b}). As coverage rises, this margin reverses, with native conditioning outperforming \talkfold at higher coverage.

\Needspace{8\baselineskip}
\subsection{Fine-grained control and test-time scaling}
\label{sec:ablation}

Beyond discrete state switching, an LLM interface lets users tune geometric precision, scale model capability or test-time reasoning, and supply example structures without retraining. We evaluate these fine-grained control and scaling axes on frozen \molone. Experimental setups, diagnostics, and full numerical tables appear in \Cref{app:data-ablation,app:metrics-ablation,app:results-ablation}.
\begin{figure}[t]
\begingroup
\sbox0{\includegraphics[width=.220\linewidth]{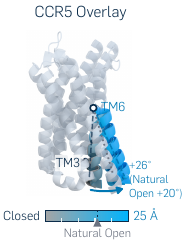}}%
\sbox2{\includegraphics[height=\ht0]{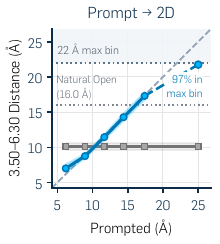}}%
\sbox4{\includegraphics[height=\ht0]{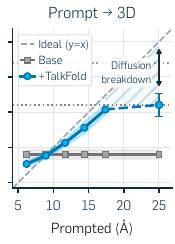}}%
\sbox6{\includegraphics[height=\ht0]{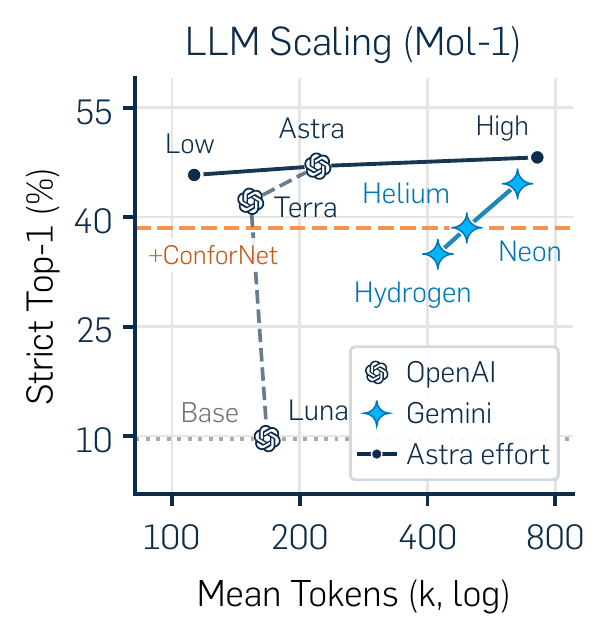}}%
\centering
\begin{minipage}[t]{\wd0}
  \raggedright{\sffamily\small\textbf{A}}\\[1.5pt]
  \usebox0
\end{minipage}\hfill
\begin{minipage}[t]{\wd2}
  \raggedright{\sffamily\small\textbf{B}}\\[1.5pt]
  \usebox2
\end{minipage}\hfill
\begin{minipage}[t]{\wd4}
  \raggedright{\sffamily\small\textbf{C}}\\[1.5pt]
  \usebox4
\end{minipage}\hfill
\begin{minipage}[t]{\wd6}
  \raggedright{\sffamily\small\textbf{D}}\\[1.5pt]
  \usebox6
\end{minipage}
\endgroup
\caption{\textbf{Continuous distance control and LLM scaling.}
\textbf{(A)} \talkfold predictions on receptor CCR5 across prompted TM3--TM6 distances ($6.5$--$25$\,\AA{}).
\textbf{(B and C)} Expected distogram distance (B) and realized 3D $\mathrm{C}_\beta$ distance (C) across TM3--TM6 positions 3.50--6.30 on Class~A GPCRs ($n=30$); shaded bands and error bars show $95\%$ confidence intervals, and hatching marks prompts beyond natural opening.
\textbf{(D)} Monomer benchmark ($n=83$, mechanism-hinted prompts) strict Top-1 accuracy versus mean total tokens per workspace (log scale) across six frontier LLMs and across low, medium, and high reasoning effort on fixed GPT-6.3 Astra.}
\label{fig:ablations}
\end{figure}

\paragraph{Fine-grained steerability.}
To test continuous natural-language steering beyond discrete states, we evaluate $30$ Class~A (rhodopsin-like) GPCRs, the largest receptor subfamily. Each receptor receives a ten-word prompt: \emph{``Set the intracellular distance between TM3 and TM6 to $X$\,\AA{}''.} Without residue indices or motif names, the LLM consistently selects the conserved TM3--TM6 ionic-lock residue pair (Ballesteros--Weinstein positions 3.50--6.30; \citealp{ballesteros1995integrated}). Raising $X$ progressively opens TM6 through intermediate conformations, as shown on receptor CCR5 (\panelref{fig:ablations}{a}), while both predicted distogram expectations and 3D separations track the target (\panelref{fig:ablations}{b,c}). Increasing $X$ beyond natural opening still saturates \molone's highest distance bin, while realized 3D separation plateaus near the experimental open-state mean.

\paragraph{Scaling model capability and test-time reasoning.}
\talkfold turns structural control into a reasoning problem where stronger frontier LLMs and larger test-time reasoning budgets improve frozen predictors without retraining. With fixed mechanism-hinted prompts and initial predictions on \molone, strict Top-1 accuracy rises monotonically across both OpenAI and Gemini models, with the strongest models outperforming \confornet (\panelref{fig:ablations}{d}). Scaling test-time reasoning effort from low to high within fixed GPT-6.3 Astra likewise increases overall accuracy monotonically, alongside deeper Python verification and lower GPCR clause error. Decomposing performance into reasoning accuracy (emitting target-consistent specifications) and 3D realization (structures satisfying their clauses) confirms that both scaling axes improve each component (\Cref{app:results-ablation}).

\par\vspace{1.5ex plus 0.5ex minus .2ex}\noindent
\begin{minipage}[t]{0.525\linewidth}
\vspace{0pt}\hyphenpenalty=50\exhyphenpenalty=50\emergencystretch=2em
{\normalsize\bfseries Few-shot prompting.}\hspace{1em}Beyond zero-shot steering, it is also natural to add active-state few-shot exemplars in the Python workspace instead of training supervised adapters. Providing one to three exemplars from the dominant Class~A subfamily steadily increases \talkfold's accuracy over \confornet (\panelref{fig:gpcr_nshot}{a}). Measuring the inter-helical distances directly from these exemplar structures refines the LLM's distance clauses and substantially reduces clause error (\panelref{fig:gpcr_nshot}{b}). Extending to five shots with structurally distinct Class~B (secretin/adhesion) exemplars introduces a subfamily trade-off, mildly reducing Class~A precision while aiding divergent receptors (\Cref{app:results-ablation}).
\end{minipage}\hfill
\begin{minipage}[t]{0.45\linewidth}
\vspace{-3pt}\centering
\hyphenpenalty=50\exhyphenpenalty=50\emergencystretch=3em\captionsetup{type=figure,justification=justified}%
\sbox0{\includegraphics[width=.482\linewidth]{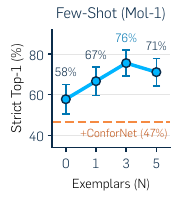}}%
\sbox2{\includegraphics[height=\ht0]{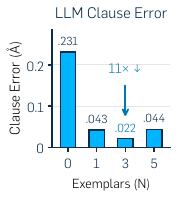}}%
\begin{minipage}[t]{\wd0}
  \raggedright{\sffamily\small\textbf{A}}\\[1pt]
  \usebox0
\end{minipage}\hfill
\begin{minipage}[t]{\wd2}
  \raggedright{\sffamily\small\textbf{B}}\\[1pt]
  \usebox2
\end{minipage}\par
\vspace{-2pt}
\caption{\textbf{Few-shot GPCR prompting.}
\textbf{(A)} Strict Top-1 accuracy ($n=45$, TM6 RMSD $\le 2$\,\AA{}; error bars show binomial $\pm$\,s.e.).
\textbf{(B)} Mean distance (\AA) by which experimental active-state pairs fall outside the LLM's specified distance interval.}
\label{fig:gpcr_nshot}
\end{minipage}\par

\Needspace{8\baselineskip}
\section{Method}
\label{sec:method}

\talkfold provides a training-free interface letting a frontier LLM steer pairwise-trunk co-folding models through their distogram head and pair representations (\Cref{fig:overview}). We first describe how the LLM grounds natural-language prompts into self-verified distance clauses (\Cref{sec:nl-to-constraints}). We then optimize these clauses in pair representations before regenerating structures (\Cref{sec:constraints-to-pair}).

\subsection{Interactive grounding and self-verification}
\label{sec:nl-to-constraints}

Because pair representations are opaque to LLMs, we use the predictor's pairwise distance distributions as a shared control interface. Given input sequences and a prompt, we run the frozen predictor once to obtain an initial 3D structure, per-token confidence scores, and distogram statistics. The LLM inspects these baseline outputs in an isolated Python workspace without ground-truth structures, grounding the prompt against the predictor's current geometry. If the initial prediction already satisfies the prompt, the LLM returns an empty specification and we skip optimization.

\paragraph{Expressive distance clauses and local flexibility.}
Otherwise, the LLM expresses its steering plan as \emph{distance clauses} over protein-residue or ligand-atom tokens. Each clause pairs an anchor token and a candidate partner set with an arbitrary bin-preference profile $w(b)\in(0,1]$ ($\max_b w(b)=1$) over the distogram bins. This profile encodes, for example, exact distances, flat-bottom tolerance intervals, one-sided bounds, or multimodal hypotheses. Three operators aggregate preferences across candidates: \emph{pair} targets one partner, \emph{exists} requires at least one match, and \emph{forall} requires every candidate to match. For local backbone rearrangements, the LLM may also mark hinges or loops as flexible without prescribing their coordinates, leaving rigid domains anchored.

\paragraph{Iterative code execution and self-verification.}
Rather than emitting clauses in a single pass, the LLM writes and executes Python scripts over a bounded number of rounds. It locates structural motifs, compares initial predicted coordinates against distogram probabilities, and refines candidate clauses. Before finalizing, it runs self-verification scripts checking mutual clause consistency and steric feasibility without re-running the predictor. After each round, we check only output schema validity---imposing no domain heuristics---until the LLM confirms its checks (\Cref{app:optimization}).

\subsection{Test-time pair-representation optimization}
\label{sec:constraints-to-pair}

Given the LLM's distance clauses, \talkfold steers the predictor by optimizing only the pair representations $Z_{\mathrm{pre}}\in\mathbb{R}^{N\times N\times D}$ of $N$ tokens entering the final trunk pass. All model weights, single representations, and earlier recycles remain fixed, requiring no retraining.

\paragraph{Localized low-rank pair update.}
To steer target geometry without disturbing unrelated regions, \talkfold optimizes a masked residual update
\begin{equation}
 Z_{\mathrm{in}}=Z_{\mathrm{pre}}+M\odot\Delta Z,
 \label{eq:block-lowrank}
\end{equation}
where $\Delta Z\in\mathbb{R}^{N\times N\times D}$ is a symmetric low-rank update in each channel. A shared binary mask $M\in\{0,1\}^{N\times N}$ localizes this update to the chain interfaces, clause tokens, and flexible residues specified by the LLM. Restricting optimization to this localized low-rank subspace preserves unmasked domains cleanly without auxiliary regularization.

\paragraph{Distogram preference objective.}
Passing $Z_{\mathrm{in}}$ through the final trunk pass and distogram head yields pairwise distance distributions $p = f_{\mathrm{dist}}(Z_{\mathrm{in}})$. Here $p_{ij}(b)$ denotes the probability of bin $b$ for token pair $(i,j)$. Given a preference profile $w(b)\in(0,1]$, we score each token pair by its negative log probability mass on preferred distances:
\begin{equation}
 \ell_{ij}(w)=-\log\sum_b p_{ij}(b)\,w(b).
 \label{eq:clause-loss}
\end{equation}
When $w(b)=1$ across an allowed interval, any sharp distribution inside that interval incurs zero loss. This steers coarse conformation while letting the predictor resolve fine atomic packing. Each clause aggregates $\ell_{ij}(w)$ across its candidate partners: the specified pair for \emph{pair}, a smooth minimum for \emph{exists}, or the worst-case candidate for \emph{forall}. Because $f_{\mathrm{dist}}$ is differentiable, we minimize the mean clause loss over $\Delta Z$ by gradient descent.

\paragraph{Structure generation.}
After optimization, the diffusion module samples 3D structures conditioned on the updated trunk representations. Because pairwise-trunk architectures share a differentiable distogram head, this single objective transfers across models regardless of native restraint channels. We provide exact parameterization, mask, and optimization details in \Cref{app:optimization}.

\section{Related work}
\label{sec:related}

\paragraph{Co-folding models and conformational steering.}
Pairwise-trunk architectures established end-to-end structure prediction for single chains and protein complexes \citep{jumper2021af2,evans2021afmultimer,baek2021rosettafold,lin2023esmfold}. Modern co-folding models---including \textsc{AlphaFold~3} \citep{abramson2024af3}, \textsc{Chai-1} \citep{boitreaud2024chai1}, \boltztwo \citep{passaro2025boltz2}, \ofthree \citep{openfold3}, \esmfoldtwo \citep{esmfold2}, and \molone \citep{molence2026mol1}---extend this paradigm to all-atom assemblies \citep{krishna2024rfaa,liu2024helixfold3,wohlwend2026boltz1}. One line of steering methods injects explicit residue-indexed restraints or state-specific templates via model-specific channels, gradient docking, or potentials \citep{heo2022multistate,stahl2023alphalink,stahl2024alphalink2,boitreaud2024chai1,feng2024colabdock,mirabello2024afunmasked,passaro2025boltz2,molence2026mol1}. Related inference-time methods steer diffusion trajectories with particle resampling or optimize conditional embeddings and pair biases against explicit numerical or distance objectives \citep{singhal2025fksteering,skreta2025fkc,shen2025fksfold,richman2025conformix,li2026embedopt,mirabello2026restrain}. A second line broadens conformational sampling through MSA perturbations, dropout, enhanced simulation, or scalar pair-representation scaling, but lacks natural-language state targeting \citep{delalamo2022sampling,stein2022speachaf,wallner2023afsample,vani2023rave,wayment2024afcluster,kalakoti2025afsample2,suzuki2026pairscale}. A third group trains learned conformational predictors or generative ensembles \citep{jing2023eigenfold,zheng2024dig,jing2024alphaflow,lu2024str2str,wang2024confdiff,bryant2024cfold,lewis2025bioemu}, or fits latent adapters for conformational transfer \citep{lee2026confornets}. In contrast, \talkfold turns the differentiable distogram head shared across pairwise-trunk co-folding models into a universal, training-free control interface. This enables versatile natural-language steering across architectures without custom adapters, training exemplars, or native restraint channels.

\paragraph{LLMs in structural biology.}
Frontier LLM agents increasingly assist biology through agentic experimental planning \citep{swanson2025virtuallab,roohani2025biodiscoveryagent,qu2026crisprgpt,gottweis2026coscientist,huang2026biomni}, autonomous protein design \citep{ghafarollahi2024protagents,anthropic2026binder,kim2026biodesignbench}, and agentic docking or structural editing \citep{yousefi2025biochemaigent,su2026protean,openai2026protein}. In parallel, sequence--text models and instruction datasets enable functional reasoning and text-guided sequence design \citep{xu2023protst,fang2024molinstructions,wang2024instructprotein,liu2025proteindt}, while multimodal models incorporate 3D structure alongside function or text \citep{queen2024procyon,hayes2025esm3,zhou2025evolla}. Yet standalone LLM agents still lag behind specialized structure predictors at global fold prediction from sequence alone \citep{openai2026protein,zheng2026dream}. Existing agentic structural workflows instead invoke folding and docking predictors through external inputs or backend-specific constraints rather than internal representations \citep{swanson2025virtuallab,yousefi2025biochemaigent,anthropic2026binder,su2026protean}. Conversely, representation steering and test-time latent optimization modify activations or noise latents directly \citep{li2023iti,zou2023repe,benhamu2024dflow}, while weight-space programming inspects and edits model weights \citep{li2026weightcode,moreira2026openwsp}. By contrast, \talkfold lets frontier LLMs ground natural-language goals into distogram objectives that directly optimize pair representations of frozen co-folding models at test time. This couples open-ended biological reasoning with all-atom structure generation across diverse biomolecular tasks without training.

\section{Conclusion}
\label{sec:conclusion}

We show that frontier LLMs steer pretrained co-folding models from natural language through pair representations, uniting biological knowledge with all-atom prediction without training. In \talkfold, shared distograms form a physical bridge: we optimize pair representations to satisfy LLM-grounded distance clauses while the frozen predictor resolves atomic structure. This architecture-agnostic interface controls monomer conformations, multi-chain switching, continuous geometry, and partial binding sites, matching or surpassing supervised adapters and native conditioning. Decoupling biological reasoning from structure generation moves beyond black-box tools, turning static scientific predictors into programmable instruments that improve alongside frontier LLMs.

\begingroup
\renewcommand{\bibfont}{\small}
\setlength{\emergencystretch}{2em}
\providecommand{\doi}[1]{}
\renewcommand{\doi}[1]{doi~\href{https://doi.org/#1}{#1}}
\setlength{\bibsep}{3.0pt plus 1pt minus 0.5pt}
\bibliographystyle{plainnat}
\bibliography{resources/citation}
\endgroup

\clearpage
\appendix
\setcounter{topnumber}{2}
\suppressfloats[t]
\captionsetup[table]{name=Table,labelfont=bf,labelsep=period,
   justification=justified,singlelinecheck=false,skip=6pt}
\crefname{table}{Table}{Tables}
\Crefname{table}{Table}{Tables}
\crefalias{section}{appendix}
\crefalias{subsection}{appendix}

\section{Benchmarks and datasets}
\label{app:benchmarks}

\Cref{tab:benchmarks} summarizes every evaluation benchmark and controllability setup used in \Cref{sec:results}, progressing from family-level monomer prompts to heterogeneous multi-chain switching, partial residue-indexed restraints, and fine-grained control and scaling diagnostics.

\begin{table}[!ht]
\caption{\textbf{Overview of evaluation benchmarks and conditioning regimes.} Summary of tasks evaluated in \Cref{sec:results}; $\Delta$ denotes inter-state reference RMSD.}
\label{tab:benchmarks}
\vspace{2pt}
\tabletextfont
\setlength{\tabcolsep}{3.0pt}
\renewcommand{\arraystretch}{1.18}
\begin{tabular*}{\linewidth}{@{\extracolsep{\fill}}>{\raggedright\arraybackslash}p{0.160\linewidth}>{\raggedright\arraybackslash}p{0.185\linewidth}>{\raggedright\arraybackslash}p{0.185\linewidth}>{\raggedright\arraybackslash}p{0.195\linewidth}>{\raggedright\arraybackslash}p{0.190\linewidth}@{}}
\toprule
\textbf{Task (Section)} & \textbf{Benchmark \& Scale} & \textbf{Guidance Input} & \textbf{Curation \& Anti-Leakage} & \textbf{Evaluation Criterion} \\
\midrule
Monomer conformational control (\Cref{sec:state}) &
Monomer benchmark \citep{lee2026confornets}: $50$ GPCR, $19$ kinase, $14$ transporter monomers; $4$ models &
One fixed bare state-name prompt per family (plus mechanism-description comparison; $0$ residue indices, $0$ exemplars) &
Excludes the $3$ \confornet training centroids; identifiers removed from prompts and inputs &
Target preference, valid backbone; nested strict ($\mathrm{RMSD}\le 2.0$\,\AA{}) and relaxed ($\le\max(2.0\,\text{\AA},$ $0.5{\times}\Delta)$) Top-1 and $\mathrm{success@5}$ ($5$ LLM calls $\times\,5$ poses $=25$) \\
\addlinespace[3pt]
Multi-chain switching (\Cref{sec:complex}) &
Curated multi-chain pairs ($21$ complexes: $9$ transport, $8$ enzymes \& chaperones, $4$ motors; $42$ tasks; \molone) &
1-sentence state-description prompt ($8$--$15$ words; $0$ residue indices) &
$20$ post-June-2023 wild-type pairs plus canonical $\beta\mathrm{E190D}$ \fone; identical sequences and shared ligands &
Target preference, clash-free, $\mathrm{TM}\ge 0.70$; nested strict ($\mathrm{C}_\alpha\ \mathrm{RMSD}\le 4.0$\,\AA{}) and relaxed ($\le\max(4.0\,\text{\AA},$ $0.5{\times}\Delta)$); directional Top-1, bidirectional Top-1, and best-of-5 ($1$ LLM call $\times\,5$ poses) \\
\addlinespace[3pt]
Partial binding-site prediction (\Cref{sec:binding}) &
\foldbench ($61$ AbAg, $35$ PP, $120$ PL; $4$ models; $n{=}60$ AbAg sweep on \molone) &
$20\%$ one-sided site residues ($\le 4.5$\,\AA) + disjoint surface exclusion ($>6.0$\,\AA) &
Derived from experimental coordinates; matched positive-site restraints across methods (exclusions to \talkfold and \molone); templates off &
Top-1 across $25$ samples ($1$ LLM call $\to 5{\times}5$ samples $=25$): DockQ~v2 Accept ($\ge 0.23$), Medium ($\ge 0.49$), High ($\ge 0.80$) for AbAg and PP; ligand $\mathrm{RMSD}<2$\,\AA{} and $\mathrm{lDDT\text{-}PLI}>0.80$ for PL; AbAg contact recovery (CSR) \\
\addlinespace[3pt]
Control and scaling (\Cref{sec:ablation}) &
Active GPCRs ($n{=}30$ sweep \& stress test); $n{=}83$ monomers; $n{=}45$ few-shot GPCRs (\molone) &
$10$-word distance prompts ($X$\,\AA); fixed mechanism-hinted prompts ($6$ LLMs \& $3$ effort levels); $1$--$5$ anonymous family CIFs &
$0$ residue indices (and $0$ motif names for distance sweep); fixed initial poses \& distograms; excludes exemplars \& OPRK homologs &
3.50--6.30 $\mathrm{C}_\beta$ distance, reasoning vs.\ realization, nested strict Top-1 and $\mathrm{success@5}$ ($\le 2.0$\,\AA{}), clause error ($1$ call $\times\,5$ poses sweep / counterfactual; $5$ calls $\times\,5$ poses scaling/few-shot) \\
\bottomrule
\end{tabular*}
\end{table}

\subsection{Monomer conformational control}
\label{app:data-state}

For monomer conformational control (\Cref{sec:state}), \citet{lee2026confornets} curate $86$ state-switching proteins with experimental structures in two functional conformations. Because \confornet trains a supervised channel-wise affine adapter on pre-trunk pair representations using one labeled target-state centroid structure per family, we exclude those three training centroids ($\kappa$-opioid receptor OPRK, PDB 8FEG; kinase IGF1R, PDB 8PYK; and transporter TM\_0287v2, PDB 6QV1). We evaluate the remaining $83$ non-centroid targets as isolated monomers without templates ($50$ GPCRs, $19$ kinases, and $14$ transporters). Inputs contain only anonymous sequences without protein, gene, UniProt, or PDB identifiers, and prompts contain no residue numbers or distance thresholds (\Cref{tab:prompts}). Primary evaluation in \Cref{sec:state} uses one bare state-name prompt per family containing zero structural mechanism words. To test whether explicit mechanism hints improve steering, we additionally evaluate expanded family-level mechanism-hinted prompts across all four backbones (\Cref{app:results-state}); those expanded prompts are also held fixed in the \Cref{sec:ablation} scaling and few-shot diagnostics.

\begin{table}[!ht]
\caption{\textbf{Monomer conformational control cohorts and verbatim prompts.} Family cohorts, scored regions, primary bare state-name prompts (\Cref{sec:state}), and expanded mechanism-hinted prompts (four-backbone comparison in \Cref{app:results-state} and scaling/few-shot diagnostics in \Cref{sec:ablation}).}
\label{tab:prompts}
\vspace{2pt}
\tabletextfont
\setlength{\tabcolsep}{3.0pt}
\renewcommand{\arraystretch}{1.18}
\begin{tabular*}{\linewidth}{@{\extracolsep{\fill}}>{\raggedright\arraybackslash}p{0.195\linewidth}>{\raggedright\arraybackslash}p{0.205\linewidth}>{\raggedright\arraybackslash}p{0.22\linewidth}>{\raggedright\arraybackslash}p{0.32\linewidth}@{}}
\toprule
\textbf{Family ($n$, Centroid)} & \textbf{Target \& Scored Region} & \textbf{Bare State-Name (Main)} & \textbf{Mechanism-Hinted Prompt} \\
\midrule
GPCRs ($n=50$; OPRK, 8FEG) &
Active state; TM6 backbone after full-chain alignment &
\emph{``Adopt the active GPCR conformation.''} &
\emph{``Adopt the active GPCR conformation, including the outward movement of the intracellular end of TM6 and the associated opening of the G-protein-binding cavity.''} \\
\addlinespace[0pt]
Kinases ($n=19$; IGF1R, 8PYK) &
DFG-out state; DFG motif and activation-loop backbone &
\emph{``Adopt the inactive DFG-out kinase conformation.''} &
\emph{``Adopt the inactive DFG-out kinase conformation, including the outward orientation of the DFG motif and the associated rearrangement of the entire activation loop.''} \\
\addlinespace[0pt]
Transporters ($n=14$; TM\_0287v2, 6QV1) &
Outward-open state; full-chain backbone &
\emph{``Adopt the outward-open transporter conformation.''} &
\emph{``Adopt the outward-open transporter conformation, including the opening of the extracellular vestibule and the associated closure of the intracellular gate.''} \\
\bottomrule
\end{tabular*}
\end{table}

\subsection{Multi-chain conformational switching}
\label{app:data-complex}

\paragraph{Curation and assembly scope.}
To test bidirectional switching across heterogeneous assemblies (\Cref{sec:complex}), we curate two-state RCSB PDB pairs deposited on or after June~1, 2023. Automated filtering retains wild-type Biological Assembly~1 pairs ($2$--$8$ chains, resolution $\le 3.5$\,\AA{}, zero nucleic acids, no substitutions, indels, or fusions) sharing identical sequences, stoichiometry, and clash-free interfaces, with global $\mathrm{C}_\alpha$ RMSD $\ge 2.5$\,\AA{} or partner-superposed RMSD $\ge 3.5$\,\AA{} ($\ge 15$ residues shifting $\ge 4.0$\,\AA{}). Filtering up to $1{,}700$ tokens with unambiguous functional state labels yields $16$ pairs. We supplement these with four additional post-June-2023 wild-type ion-pump and motor pairs up to $3{,}362$ tokens---human $\mathrm{Na^+,K^+}$-ATPase, \emph{A.\ baumannii} \fone, the $4$-chain actomyosin-1c core trimmed from $5$-chain Assembly~1, and \emph{V.\ cholerae} PilU---plus the canonical pre-2023 \emph{Bacillus} sp.~PS3 $\beta\mathrm{E190D}$ \fone\ dwell pair ($3{,}455$ tokens). Together, these $21$ complexes ($42$ directional tasks) span membrane transport ($n=9$), soluble enzymes and chaperones ($n=8$), and molecular motors ($n=4$; \Cref{tab:multichain}).

\paragraph{Shared inputs and identifier-free prompts.}
To prevent chemical composition from revealing the target state, both directions receive identical protein sequences and identical co-bound ligands. Excluding trivial solvents, buffer ions, glycans, and small molecules with $<8$ heavy atoms, we retain one representative copy per matched non-ion ligand species on shared or apo pairs (except canonical \fone, which retains matched $5\,\mathrm{ATP}+1\,\mathrm{ADP}+6\,\mathrm{Mg^{2+}}$), and omit any state-differentiating substrates, nucleotides, or cleaved phosphate (\Cref{tab:multichain}). Each directional task uses a single-sentence state description ($8$--$15$ words) containing no PDB or UniProt identifiers, residue numbers, species or drug names, or geometric values---for example, for $\mathrm{Na^+,K^+}$-ATPase E2P: \emph{``Adopt the phosphorylated outward-open E2P conformation of the heterotrimeric sodium-potassium ATPase pump.''}

\begin{table}[!t]
\caption{\textbf{Curated bidirectional multi-chain switching benchmark.} Twenty-one complexes ($42$ tasks) evaluated in \Cref{sec:complex}, grouped by biological functional class ($9$ membrane transport, $8$ soluble enzymes and chaperones, $4$ molecular motors). Shared Ligands lists the identical ligand input supplied for both directions (one representative copy per shared non-ion species, except canonical \fone\ which retains matched nucleotide stoichiometry; \emph{excl.} lists state-differentiating ligands omitted to prevent leakage). Inter-State Shift reports global $\mathrm{C}_\alpha$ RMSD (\AA), partner-superposed $\mathrm{C}_\alpha$ RMSD aligned on the largest chain (\AA), and the count of mobile residues shifting $\ge 4.0$\,\AA{}.}
\label{tab:multichain}
\vspace{2pt}
\tablecompactfont
\setlength{\tabcolsep}{1.5pt}
\renewcommand{\arraystretch}{1.16}
\begin{tabular*}{\linewidth}{@{\extracolsep{\fill}}>{\raggedright\arraybackslash}p{0.188\linewidth}l>{\raggedright\arraybackslash}p{0.218\linewidth}>{\raggedright\arraybackslash}p{0.210\linewidth}rrr@{}}
\toprule
& & & & \multicolumn{3}{c}{\textbf{Inter-State Shift}} \\
\cmidrule(lr){5-7}
\textbf{Complex (Organism)} & \textbf{Stoichiometry} & \textbf{State A $\leftrightarrow$ State B (PDB)} & \textbf{Shared Ligands} & \textbf{Global (\AA)} & \textbf{Partner (\AA)} & \textbf{Mobile} \\
\midrule
\multicolumn{7}{@{}l}{\textbf{Membrane transport ($n=9$)}} \\
PaMsbA (\emph{P.\ aeruginosa}) & $\mathrm{A}_2$ & Outward-occluded (9BD6) $\leftrightarrow$ Outward-open (9BD7) & $1{\times}\text{AD9}$ ($\text{ADP-VO}_4$) & 4.88 & 5.53 & 292 \\
IrtAB (\emph{M.\ thermoresistibile}) & $\mathrm{AB}$ & Inward-facing (9G2V) $\leftrightarrow$ Outward-occluded (9G2Z) & None (excl.\ ADP/ATP) & 6.28 & 8.12 & 840 \\
SbmA (\emph{E.\ coli}) & $\mathrm{A}_2$ & Inward-occluded (9G3G) $\leftrightarrow$ Inward-open (9G3F) & $1{\times}\text{PGT}$ lipid & 2.51 & 3.11 & 61 \\
YtrEF (\emph{B.\ subtilis}) & $\mathrm{A_2B_2}$ & $\text{ADP-VO}_4$ (9O9Y) $\leftrightarrow$ Apo (9O9X) & None (excl.\ $\text{ADP-VO}_4$) & 9.66 & 13.88 & 1{,}055 \\
CydDC (\emph{E.\ coli}) & $\mathrm{AB}$ & Heme inward (9XUO) $\leftrightarrow$ ATP return (9XNP) & None (excl.\ heme/ATP) & 4.35 & 6.02 & 397 \\
KdpFABC (\emph{E.\ coli}) & $\mathrm{ABCD}$ & Apo E1 (9ZWK) $\leftrightarrow$ E1-ATP (9ZWL) & $1{\times}\text{9Y0}$ lipid (excl.\ ATP) & 2.77 & 6.07 & 101 \\
$\mathrm{Na^+,K^+}$-ATPase (\emph{H.\ sapiens}) & $\alpha_1\beta_1\mathrm{FXYD1}$ & $\mathrm{Na^+}$ E1 (9RON) $\leftrightarrow$ Outward E2P (9ROQ) & None (excl.\ ATP) & 10.14 & 9.12 & 960 \\
nhTMEM16 (\emph{F.\ vanettenii})$^*$ & $\mathrm{A}_2$ & Closed (8TOI) $\leftrightarrow$ Open (8TOL) & $1{\times}\text{PGW}$ lipid & 3.11 & 3.18 & 207 \\
P2X4 receptor (\emph{H.\ sapiens}) & $\mathrm{A}_3$ & Apo closed (9BQH) $\leftrightarrow$ Desensitized (9C48) & None (excl.\ ATP) & 3.35 & 5.94 & 204 \\
\midrule
\multicolumn{7}{@{}l}{\textbf{Soluble enzymes and chaperones ($n=8$)}} \\
Ribokinase (\emph{B.\ suis}) & $\mathrm{A}_2$ & ADP open (11BL) $\leftrightarrow$ ATP closed (13JB) & None (excl.\ ADP/ATP) & 2.53 & 7.69 & 44 \\
Glucokinase-1 (\emph{K.\ lactis}) & $\mathrm{A}_2$ & Hexose closed (9F3J) $\leftrightarrow$ Apo open (9F3O) & None (excl.\ mannose) & 3.48 & 5.13 & 192 \\
UMPK (\emph{S.\ aureus}) & $\mathrm{A}_6$ & UDP-bound (9UVO) $\leftrightarrow$ ATP/GTP (9UY1) & None (excl.\ UDP/ATP/GTP/ADP) & 4.65 & 8.12 & 461 \\
TrpRS (\emph{E.\ coli}) & $\mathrm{A}_2$ & Closed-closed (9M1F) $\leftrightarrow$ Open-closed (9M1G) & $1{\times}\text{9E0}$ (inhibitor) $+ 1{\times}\text{ATP}$ & 2.98 & 4.74 & 89 \\
GluRS (\emph{C.\ pneumoniae}) & $\mathrm{A}_2$ & Apo (9Z2X) $\leftrightarrow$ ATP-bound (9Z2Y) & None (excl.\ ATP) & 3.34 & 10.69 & 184 \\
PCC (\emph{H.\ sapiens})$^\S$ & $\alpha\beta_{\mathrm{a}}\beta_{\mathrm{b}}$ & CT-engaged (9UH6) $\leftrightarrow$ BC-engaged (9UHR) & Propionyl-CoA $+$ biotin (excl.\ ADP/ATP) & 5.22 & 2.42 & 140 \\
GTPase GM4951 (\emph{M.\ musculus}) & $\mathrm{A}_2$ & GDP-bound (9N2Q) $\leftrightarrow$ Apo (9N6D) & None (excl.\ GDP) & 2.87 & 5.60 & 96 \\
HtpG N+M (\emph{S.\ elongatus}) & $\mathrm{A}_2$ & Semi-closed (9O3A) $\leftrightarrow$ Fully closed (9O3C) & $1{\times}\text{ANP}$ (AMP-PNP) & 1.81 & 3.70 & 22 \\
\midrule
\multicolumn{7}{@{}l}{\textbf{Molecular motors ($n=4$)}} \\
\fone\ $\beta\mathrm{E190D}$ (\emph{Bacillus} PS3)$^\dagger$ & $\alpha_3\beta_3\gamma$ & Catalytic (7L1R) $\leftrightarrow$ Binding (7L1Q) & $5\,\mathrm{ATP}{+}1\,\mathrm{ADP}{+}6\,\mathrm{Mg}$ (excl.\ $\mathrm{P_i}$) & 4.05 & 5.80 & 628 \\
\fone\ (\emph{A.\ baumannii})$^\parallel$ & $\alpha_3\beta_3\gamma\varepsilon$ & C2b partially extended $\varepsilon$ (24DL) $\leftrightarrow$ C1a extended $\varepsilon$ (24DH) & None (excl.\ ATP/ADP/$\mathrm{P_i}$) & 6.09 & 9.04 & 986 \\
Actomyosin-1c (Mouse/Rabbit)$^\ddagger$ & $\mathrm{A}_2\mathrm{MC}$ & ADP-A (9CFU) $\leftrightarrow$ Rigor (9CFX) & None (excl.\ ADP/Mg) & 5.78 & 7.85 & 723 \\
PilU (\emph{V.\ cholerae}) & $\mathrm{A}_6$ & Circular (9Q6W) $\leftrightarrow$ Oval (9Q6M) & None (apo) & 4.64 & 8.04 & 933 \\
\bottomrule
\end{tabular*}
\vspace{2pt}
\raggedright\scriptsize $^*$\emph{Fusarium vanettenii} (syn.\ \emph{Nectria haematococca}). $^\S$Evaluated assembly comprises one $\alpha$ chain and two distinct $\beta$ fragments ($292$ and $247$ residues). $^\dagger$Pre-2023 canonical $\beta\mathrm{E190D}$ rotary motor (\citealp{sobti2021six}); cleaved $\mathrm{P_i}$ omitted to match dwell stoichiometry. $^\parallel$Structural cryo-EM states with partially extended (C2b) vs.\ extended (C1a) $\varepsilon$-CTD; benchmark prompts target non-inhibitory vs.\ inhibitory $\varepsilon$ conformations. $^\ddagger$Mixed-species $4$-chain core (mouse myosin-1c and calmodulin with two rabbit skeletal $\alpha$-actin subunits; $1{,}691$ tokens) trimmed from Biological Assembly~1 to the myosin-contacting actin dimer.
\end{table}

\subsection{Partial binding-site structure prediction}
\label{app:data-binding}

For the partial binding-site benchmark (\Cref{sec:binding}), we evaluate $216$ complexes paired across \molone, \boltztwo, \ofthree, and \esmfoldtwo without structural templates: $61$ antibody--antigen complexes (FB-AbAg, released after June~1, 2023, $\le 900$ tokens), $35$ protein--protein complexes (FB-PP, released after June~1, 2023), and $120$ protein--ligand complexes (FB-PL) from \foldbench \citep{foldbench2025}.

Adapting \citet{molence2026mol1}, restraints are derived strictly from experimental heavy-atom coordinates for a single dominant partner chain $b^*$ (the ligand in FB-PL, partner protein in FB-PP, or primary antibody chain in FB-AbAg). Given the full experimental binding site $T(b^*)$ (all receptor or antigen residues within $4.5$\,\AA{} of $b^*$, requiring $|T(b^*)|\ge 2$), we sample $k=\lceil 0.20\,|T(b^*)|\rceil$ residues uniformly from $T(b^*)$ (the receptor or antigen side only) alongside a disjoint solvent-exposed surface patch of $3$--$8$ residues at $>6.0$\,\AA{} from $b^*$ (whereas \citet{molence2026mol1} sample $3$--$12$ exclusion residues during training and omit exclusions at benchmark inference). For exclusions, the $3$--$8$-residue surface patch sits on the receptor or antigen side in $198/216$ complexes ($50/61$ FB-AbAg, $28/35$ FB-PP, and $120/120$ FB-PL); on $31$ of those $50$ antigen-side FB-AbAg complexes, the exclusion is enforced against multiple antibody chains (e.g., heavy and light chains) rather than only $b^*$. In the remaining $18/216$ complexes ($11$ FB-AbAg and $7$ FB-PP) whose receptor or antigen lacks a qualifying surface patch, the exclusion patch is instead sampled on the partner side against the receptor or antigen (against two antigen chains on one FB-AbAg complex). Native conditioning (\texttt{+Constraint}) receives the identical positive site and exclusion patch through \molone's constraint input channels, and the positive site ($\le 4.5$\,\AA{}) through \boltztwo's pocket conditioning with diffusion steering potentials enabled (\texttt{force:\,true}; \boltztwo provides no exclusion channel).

For the sparse-to-dense coverage sweep in \panelref{fig:binding}{b}, we build nested antigen epitope subsets $c\in\{10,30,60,100\}\%$ alongside the $c=0\%$ baseline. Each subset shares the same fixed exclusion patch across $n=60$ matched FB-AbAg targets (excluding \texttt{8D9Z}, which produced no valid specification across the sweep) and uses the same single-specification $5{\times}5$ rollout protocol as the main \foldbench benchmark (\Cref{app:optimization}).

\subsection{Fine-grained control and scaling setups}
\label{app:data-ablation}

This subsection details the three controllability and scaling protocols evaluated in \Cref{sec:ablation}.

\paragraph{Continuous and counterfactual GPCR distance steering.}
Across $30$ Class~A GPCRs on frozen \molone, we evaluate five target TM3--TM6 separations per receptor ($150$ conditions) using the residue-free ten-word distance prompt. Because position 6.30 is unresolved in six of the $30$ experimental reference structures ($3$ inactive, $4$ active), we set the five receptor-specific scalar targets $X$ (mean $6.2$--$17.4$\,\AA{}) from the universally resolved 3.50--6.34 experimental span ($6.2$--$14.4$\,\AA{}; inactive, two equally spaced intermediates, and active) plus $3.0$\,\AA{} beyond active, without naming any residue positions in the prompt. We additionally stress-test a counterfactual $25$\,\AA{} distance prompt beyond natural opening on all $30$ receptors and run a six-state sweep ($6.5$--$25$\,\AA{}) on CCR5.

\paragraph{Language-model and reasoning-effort scaling.}
We evaluate six current-generation OpenAI and Gemini models on frozen \molone across the $n=83$ non-centroid monomer benchmark (\Cref{app:data-state}): GPT-6 Luna, GPT-6.1 Terra, GPT-6.3 Astra, Gemini Hydrogen, Gemini Helium, and Gemini Neon. The mechanism-hinted family prompts (\Cref{tab:prompts}), initial predictions, and initial distograms remain fixed across all models. To isolate test-time reasoning compute within a single checkpoint, we evaluate fixed GPT-6.3 Astra at low, medium (default), and high reasoning effort under the same setup ($5$ independent calls $\times\,5$ poses per target).

\paragraph{Few-shot family-exemplar prompting.}
On frozen \molone (using the mechanism-hinted GPCR prompt from \Cref{tab:prompts}), we append one sentence pointing the LLM to $1$, $3$, or $5$ nested anonymous active-state $7$TM CIF exemplars (using UniProt/GPCRdb entry names throughout): $1$-shot supplies the \confornet centroid OPRK (PDB 8FEG, Class~A); $3$-shot adds Class~A MC4R (7PIU) and C5AR1 (7Y65); $5$-shot adds Class~B1 CRFR1 (6PB0) and Class~B2 AGRG3 (7D77). Removing the five receptors sharing sequence homology or chimeric-segment overlap with OPRK (OPRM, SSR2, NTR1, CXCR3, HRH2) from the $50$ non-centroid GPCRs leaves $n=45$ evaluation targets ($40$ Class~A and $5$ non-Class-A: GLP1R, CALRL, AGRE5, FZD7, and SMO).

\FloatBarrier

\section{Evaluation metrics}
\label{app:metrics}

\subsection{Monomer conformational control}
\label{app:metrics-state}

On the monomer benchmark (\Cref{sec:state}), we measure target-region backbone ($\mathrm{N, C_\alpha, C, O}$) RMSD over the regions defined by \citet{lee2026confornets} (\Cref{tab:prompts}), adapting their $2.0$\,\AA{} cutoff and kinase half-shift threshold into strictly nested success tiers ($\text{strict}\subseteq\text{relaxed}$) across all three families. Both tiers require a geometrically valid backbone (adjacent $\mathrm{C}_\alpha<4.5$\,\AA{}, peptide $\mathrm{C}\text{--}\mathrm{N}<2.0$\,\AA{}, and no non-adjacent backbone atom pair $<1.0$\,\AA{}) and closer RMSD to the requested target than to the alternative state ($\mathrm{RMSD}_{\mathrm{target}} < \mathrm{RMSD}_{\mathrm{alt}}$); \emph{strict} success requires $\mathrm{RMSD}_{\mathrm{target}}\le 2.0$\,\AA{}, while \emph{relaxed} success allows $\mathrm{RMSD}_{\mathrm{target}}\le \max(2.0\,\text{\AA}, 0.5\times\text{inter-state region RMSD})$ (whereas \citet{lee2026confornets} apply target-versus-alternative comparison and the half-shift threshold only to their relaxed kinase evaluation). Moreover, whereas \citet{lee2026confornets} estimate unranked bootstrap $\mathrm{success@5}$ across $100$ samples ($10\times 10$), we evaluate test-time confidence selection via pooled Top-1 and confidence-ranked $\mathrm{success@5}$ (S@5) across all $25$ generated samples ($5\times 5$). Across all $5{\times}5$ ($25$-sample) benchmarks in this paper, Top-1 and $\mathrm{success@5}$ evaluate whether the single highest-confidence prediction or at least one of the five highest-confidence predictions---ranked across all $25$ generated samples by each model's native confidence score---satisfies the success criterion ($\text{Top-1}\subseteq\mathrm{success@5}$). For the four-backbone prompt-abstraction comparison (\Cref{app:results-state}), we also audit autonomous motif recovery across non-empty bare state-name reasoning traces alongside the reasoning accuracy and 3D realization diagnostics defined in \Cref{app:metrics-ablation}.

\subsection{Multi-chain conformational switching}
\label{app:metrics-complex}

For multi-chain assemblies (\Cref{sec:complex}), we extend the nested strict/relaxed criterion from \Cref{app:metrics-state} with two assembly-level adaptations while keeping target preference ($\mathrm{RMSD}_{\mathrm{target}}<\mathrm{RMSD}_{\mathrm{alt}}$) unchanged. First, in place of local $2.0$\,\AA{} backbone RMSD, we evaluate symmetry-aware global $\mathrm{C}_\alpha$ RMSD at $\le 4.0$\,\AA{} (\emph{strict}) or $\le\max(4.0\,\text{\AA}, 0.5{\times}\Delta)$ (\emph{relaxed}), breaking interchangeable-chain permutation ties within $0.05$\,\AA{} by direction-specific unique contacts. Second, in place of single-chain backbone continuity, we enforce a steric clash filter (zero non-bonded $\mathrm{C}_\alpha$ pairs $<2.0$\,\AA{} and $\le 2\%$ of residues with non-bonded $\mathrm{C}_\alpha$ neighbors $<3.0$\,\AA{}) and subunit fold preservation (minimum subunit $\mathrm{TM\text{-}score}\ge 0.70$ \citep{zhang2004scoring} over chains with $\ge 30$ residues, excluding the $29$-residue KdpF peptide in KdpFABC). We report \emph{directional Top-1 accuracy} across all $42$ requests, \emph{bidirectional Top-1 switching} across $21$ complexes (both directions pass at Top-1), and \emph{bidirectional best-of-five reachability} across $21$ complexes (both directions pass in at least one of five samples). In \Cref{tab:motor_diagnosis}, continuous best-of-five diagnostics report the minimum-target-RMSD pose among the five samples.

\paragraph{Auxiliary diagnostics.}
Mobile-residue $\mathrm{C}_\alpha$ RMSD (\panelref{fig:multichain_quant}{b}) is computed after global complex superposition over residues shifting $\ge 4.0$\,\AA{} between experimental states. As a stricter secondary check in \Cref{app:results-complex}, a \emph{contact-gated evaluator} requires clash-free target preference ($\mathrm{RMSD}_{\mathrm{target}} < \mathrm{RMSD}_{\mathrm{alt}}$), either global $\mathrm{C}_\alpha$ RMSD $\le 4.0$\,\AA{} or partner-superposed RMSD $\le 5.0$\,\AA{} with $\ge 50\%$ fractional global progress toward the target, mean monomer RMSD $\le 3.0$\,\AA{}, and state-unique contact thresholds ($\ge 50\%$ target inter-chain unique contact recall exceeding the alternative when $\ge 3$ target inter-chain contacts exist, falling back to $\ge 50\%$ intra-chain unique contacts or moving-residue RMSD $\le 4.5$\,\AA{} otherwise, plus $<50\%$ alternative inter-chain contact recall when $\ge 3$ exist).

\subsection{Partial binding-site structure prediction}
\label{app:metrics-binding}

On \foldbench (\Cref{sec:binding}), we score FB-AbAg and FB-PP interfaces using official DockQ~v2.1.3 \citep{mirabello2024dockq} averaged across true cross-partner native interfaces (excluding intra-antibody heavy--light interfaces). We report Accept ($\mathrm{DockQ}\ge 0.23$), Medium ($\ge 0.49$), and High ($\ge 0.80$) tiers; Top-1 clash rate counts predictions with $>0.2\%$ non-bonded $\mathrm{C}_\alpha$ clash fraction ($<2.8$\,\AA{}). For \ofthree mmCIF outputs that omit \texttt{\_atom\_site.occupancy} or \texttt{\_entity.type}/\texttt{\_struct\_asym}, we populate unit occupancy ($1.00$) or chain-entity types solely at parse time without altering coordinates. On FB-PL, success requires symmetry-aware ligand $\mathrm{RMSD}<2.0$\,\AA{} and $\mathrm{lDDT\text{-}PLI}>0.80$ computed with OpenStructure~2.12.0 (\texttt{ost compare-ligand-structures -{}-lddt-pli -{}-rmsd \mbox{-{}-fault-tolerant}}), matching \foldbench. Across $5{\times}5$ ($25$) samples rolled out from one steering specification per target (\Cref{app:optimization}), we report the Top-1 pass rate selected across all $25$ samples by each model's native confidence score. Reference-site contact satisfaction rate (CSR; \panelref{fig:binding}{b}) measures the percentage of residues in $T(b^*)$ placed within $4.5$\,\AA{} of partner chain $b^*$.

\subsection{Fine-grained control and scaling diagnostics}
\label{app:metrics-ablation}

Here we define the diagnostics for \Cref{sec:ablation}. For continuous and counterfactual GPCR steering, because the residue-free prompt autonomously steers the canonical 3.50--6.30 ionic-lock pair (\Cref{app:results-ablation}), we measure post-steering expected distogram distance and realized 3D $\mathrm{C}_\beta$ separation on 3.50--6.30 against the prompted scalar $X$. Here \molone groups distances $>21.6875$\,\AA{} into its final overflow bin, the $16.0$\,\AA{} natural-open reference line marks the experimental active-state 3.50--6.30 mean across the $26/30$ receptors resolving position 6.30, and backbone geometric validity requires no $\mathrm{C}_\alpha$ break $>4.5$\,\AA{} or non-adjacent $\mathrm{C}_\alpha$ clash $<2.0$\,\AA{}.

For LLM and effort scaling (\Cref{app:results-ablation}), we decompose nested strict Top-1 success across steered seeds (seeds with non-empty specifications) into \emph{reasoning accuracy} and \emph{3D realization}. A clause is satisfied on a structure when its normalized log-preference penalty is $\le 1.5$ or its distance falls within $1.0$\,\AA{} of the preferred interval, and discriminates states when its target-state penalty is at least $0.2$ lower than on the alternative state. \emph{Reasoning accuracy} is the specification-level fraction of steered seeds achieving $\ge 60\%$ target-state clause satisfaction and $\ge 50\%$ state discrimination; \emph{3D realization} is the mean fraction of a specification's clauses satisfied by the generated Top-1 structure across steered seeds. We also record mean all-turn tokens (input including cached reads plus output), reasoning output tokens, inner Python tool calls, and wall-clock latency per LLM call. For few-shot prompting, we report nested strict Top-1 and confidence-ranked $\mathrm{success@5}$, Top-1 median and mean TM6 RMSD, and mean \emph{clause distance error} (the mean distance in \AA{} by which experimental active-state pairs fall outside the LLM's preferred clause interval; \panelref{fig:gpcr_nshot}{b}).

\FloatBarrier

\section{Additional results}
\label{app:results}

\subsection{Monomer conformational control}
\label{app:results-state}

\Cref{tab:monomer_results} reports primary bare state-name results across all four co-folding models on the $n=83$ non-centroid monomer benchmark (\Cref{sec:state}). \talkfold improves relaxed $\mathrm{success@5}$ over unsteered baselines on every model--family pair and outperforms prior training-free baselines on GPCRs and transporters, while surpassing supervised \confornet across most GPCR and transporter settings (trailing modestly only on \ofthree). On kinases, relaxed $\mathrm{success@5}$ improves over unsteered baselines on all four backbones, whereas strict full-loop accuracy remains low because bare DFG-out prompts leave the surrounding activation loop under-determined at $\le 2.0$\,\AA{}.

\begin{table}[!t]
\caption{\textbf{Monomer conformational control across four co-folding models (bare state-name prompts).} Across $5{\times}5$ ($25$) samples under nested $\text{strict}\subseteq\text{relaxed}$ criteria (\Cref{sec:state}), columns report Top-1 and confidence-ranked $\mathrm{success@5}$ pass rates (\%, $\uparrow$) for each protein family. Centroid-template conditioning is omitted on template-free \esmfoldtwo. Bold marks the best value per column within each backbone block (both marked on ties).}
\label{tab:monomer_results}
\vspace{2pt}
\begingroup
\tablefont
\setlength{\tabcolsep}{1.6pt}
\renewcommand{\arraystretch}{1.18}
\begin{NiceTabular*}{\linewidth}{@{\extracolsep{\fill}}lrrrrrrrrrrrr@{}}
\toprule
& \multicolumn{4}{c}{\textbf{GPCR ($n=50$)}} & \multicolumn{4}{c}{\textbf{Kinase ($n=19$)}} & \multicolumn{4}{c}{\textbf{Transporter ($n=14$)}} \\
\cmidrule(lr){2-5}\cmidrule(lr){6-9}\cmidrule(lr){10-13}
& \multicolumn{2}{c}{\textbf{Top-1}} & \multicolumn{2}{c}{\textbf{Success@5}} & \multicolumn{2}{c}{\textbf{Top-1}} & \multicolumn{2}{c}{\textbf{Success@5}} & \multicolumn{2}{c}{\textbf{Top-1}} & \multicolumn{2}{c}{\textbf{Success@5}} \\
\cmidrule(lr){2-3}\cmidrule(lr){4-5}\cmidrule(lr){6-7}\cmidrule(lr){8-9}\cmidrule(lr){10-11}\cmidrule(lr){12-13}
\textbf{Model} & \textbf{Strict} & \textbf{Relaxed} & \textbf{Strict} & \textbf{Relaxed} & \textbf{Strict} & \textbf{Relaxed} & \textbf{Strict} & \textbf{Relaxed} & \textbf{Strict} & \textbf{Relaxed} & \textbf{Strict} & \textbf{Relaxed} \\
\midrule
\molone & 4.00 & 4.00 & 4.00 & 6.00 & 10.53 & 21.05 & 15.79 & 26.32 & 28.57 & 42.86 & 35.71 & 50.00 \\
\hspace{0.6em}$+$Template & 6.00 & 6.00 & 10.00 & 10.00 & \textbf{21.05} & \textbf{36.84} & \textbf{21.05} & 36.84 & 21.43 & 28.57 & 42.86 & 50.00 \\
\hspace{0.6em}$+$\textsc{ConforMix} & 10.00 & 16.00 & 16.00 & 18.00 & 0.00 & 21.05 & 5.26 & 26.32 & 14.29 & 42.86 & 28.57 & 42.86 \\
\hspace{0.6em}$+$\confornet & 50.00 & 50.00 & 58.00 & 60.00 & 10.53 & 26.32 & 10.53 & 31.58 & 35.71 & 42.86 & 57.14 & \textbf{78.57} \\
\rowcolor{rowhl}\hspace{0.6em}$+$\talkfold & \textbf{64.00} & \textbf{74.00} & \textbf{74.00} & \textbf{82.00} & 5.26 & \textbf{36.84} & 5.26 & \textbf{42.11} & \textbf{57.14} & \textbf{78.57} & \textbf{64.29} & \textbf{78.57} \\
\midrule
\boltztwo & 8.00 & 10.00 & 12.00 & 14.00 & 15.79 & 26.32 & 21.05 & 31.58 & 21.43 & 21.43 & 21.43 & 21.43 \\
\hspace{0.6em}$+$Template & 10.00 & 10.00 & 12.00 & 14.00 & 15.79 & 26.32 & 21.05 & 31.58 & 28.57 & 28.57 & 28.57 & 28.57 \\
\hspace{0.6em}$+$\textsc{ConforMix} & 8.00 & 8.00 & 10.00 & 10.00 & 10.53 & 31.58 & 15.79 & 47.37 & 14.29 & 14.29 & 21.43 & 21.43 \\
\hspace{0.6em}$+$\confornet & 44.00 & 44.00 & 58.00 & 60.00 & 10.53 & 21.05 & 10.53 & 21.05 & 35.71 & 57.14 & 35.71 & 57.14 \\
\rowcolor{rowhl}\hspace{0.6em}$+$\talkfold & \textbf{60.00} & \textbf{64.00} & \textbf{74.00} & \textbf{78.00} & \textbf{21.05} & \textbf{52.63} & \textbf{26.32} & \textbf{63.16} & \textbf{50.00} & \textbf{71.43} & \textbf{57.14} & \textbf{71.43} \\
\midrule
\ofthree & 18.00 & 22.00 & 28.00 & 32.00 & \textbf{5.26} & \textbf{21.05} & 5.26 & 21.05 & 14.29 & 28.57 & 21.43 & 35.71 \\
\hspace{0.6em}$+$Template & 24.00 & 28.00 & 30.00 & 34.00 & \textbf{5.26} & \textbf{21.05} & 5.26 & 26.32 & 14.29 & 28.57 & 21.43 & 28.57 \\
\hspace{0.6em}$+$\textsc{ConforMix} & 24.00 & 24.00 & 30.00 & 30.00 & 0.00 & 10.53 & 0.00 & 21.05 & 35.71 & 50.00 & 35.71 & 57.14 \\
\hspace{0.6em}$+$\confornet & \textbf{46.00} & \textbf{50.00} & \textbf{56.00} & \textbf{60.00} & \textbf{5.26} & \textbf{21.05} & \textbf{15.79} & 31.58 & 42.86 & \textbf{71.43} & \textbf{64.29} & \textbf{78.57} \\
\rowcolor{rowhl}\hspace{0.6em}$+$\talkfold & 42.00 & \textbf{50.00} & 46.00 & 54.00 & \textbf{5.26} & \textbf{21.05} & 5.26 & \textbf{36.84} & \textbf{50.00} & 64.29 & 50.00 & 71.43 \\
\midrule
\esmfoldtwo & 2.00 & 2.00 & 6.00 & 8.00 & \textbf{10.53} & 26.32 & \textbf{10.53} & 31.58 & 28.57 & 35.71 & 28.57 & 35.71 \\
\hspace{0.6em}$+$\textsc{ConforMix} & 14.00 & 22.00 & 24.00 & 32.00 & 0.00 & 21.05 & 0.00 & 21.05 & 7.14 & 21.43 & 21.43 & 42.86 \\
\hspace{0.6em}$+$\confornet & 48.00 & 52.00 & 52.00 & 60.00 & 0.00 & 5.26 & 5.26 & 15.79 & 28.57 & 42.86 & 35.71 & 50.00 \\
\rowcolor{rowhl}\hspace{0.6em}$+$\talkfold & \textbf{62.00} & \textbf{72.00} & \textbf{70.00} & \textbf{76.00} & 5.26 & \textbf{36.84} & \textbf{10.53} & \textbf{42.11} & \textbf{50.00} & \textbf{64.29} & \textbf{50.00} & \textbf{64.29} \\
\bottomrule
\end{NiceTabular*}\par
\endgroup
\end{table}

\paragraph{Four-backbone comparison with mechanism-hinted prompts.}
\Cref{tab:prompt_abstraction} compares bare state-name prompts against expanded mechanism-hinted prompts (\Cref{tab:prompts}) across all four backbones at matched token compute ($215.5$--$230.5k$ versus $220.7$--$236.4k$ mean tokens per LLM call). Pooled across backbones, bare state names match hinted prompts on accuracy while slightly improving reasoning accuracy on every backbone and lowering Top-1 median RMSD on three of four backbones (all except \ofthree). Auditing non-empty bare reasoning traces confirms autonomous invocation of canonical GPCR motifs (TM6 displacement, ionic lock, and NPxxY), sequence-anchored kinase DFG clauses, and reciprocal transporter gate pairs without hints. Omitting explicit activation-loop hints nearly halves kinase clause counts and matches or improves relaxed kinase recovery on stronger-realization backbones, whereas explicit hints benefit lower-realization \ofthree on $\mathrm{success@5}$ and kinase recovery.

\begin{table}[!t]
\caption{\textbf{Bare state-name versus mechanism-hinted prompts across four co-folding models.} Across $5{\times}5$ ($25$) samples under nested $\text{strict}\subseteq\text{relaxed}$ criteria ($n=83$; \Cref{app:data-state}), \textbf{(A)} reports per-family Top-1 and confidence-ranked $\mathrm{success@5}$ pass rates (\%, $\uparrow$), matching \Cref{tab:monomer_results}; \textbf{(B)} reports overall $83$-target Top-1 and $\mathrm{success@5}$ pass rates (\%, $\uparrow$), Top-1 median target-region RMSD (\AA{}, $\downarrow$), reasoning accuracy (\%, $\uparrow$), and 3D realization (\%, $\uparrow$). Bold marks the better prompt per column within each backbone block (omitted on ties).}
\label{tab:prompt_abstraction}
\vspace{2pt}
\noindent\raggedright\footnotesize\textbf{(A) Per-family full breakdown}\par\vspace{2pt}
\begingroup
\tablefont
\setlength{\tabcolsep}{1.4pt}
\renewcommand{\arraystretch}{1.18}
\begin{tabular*}{\linewidth}{@{\extracolsep{\fill}}llrrrrrrrrrrrr@{}}
\toprule
& & \multicolumn{4}{c}{\textbf{GPCR ($n=50$)}} & \multicolumn{4}{c}{\textbf{Kinase ($n=19$)}} & \multicolumn{4}{c}{\textbf{Transporter ($n=14$)}} \\
\cmidrule(lr){3-6}\cmidrule(lr){7-10}\cmidrule(lr){11-14}
& & \multicolumn{2}{c}{\textbf{Top-1}} & \multicolumn{2}{c}{\textbf{Success@5}} & \multicolumn{2}{c}{\textbf{Top-1}} & \multicolumn{2}{c}{\textbf{Success@5}} & \multicolumn{2}{c}{\textbf{Top-1}} & \multicolumn{2}{c}{\textbf{Success@5}} \\
\cmidrule(lr){3-4}\cmidrule(lr){5-6}\cmidrule(lr){7-8}\cmidrule(lr){9-10}\cmidrule(lr){11-12}\cmidrule(lr){13-14}
\textbf{Backbone} & \textbf{Prompt} & \textbf{Strict} & \textbf{Relaxed} & \textbf{Strict} & \textbf{Relaxed} & \textbf{Strict} & \textbf{Relaxed} & \textbf{Strict} & \textbf{Relaxed} & \textbf{Strict} & \textbf{Relaxed} & \textbf{Strict} & \textbf{Relaxed} \\
\midrule
\molone & State-name & \textbf{64.00} & \textbf{74.00} & \textbf{74.00} & \textbf{82.00} & 5.26 & \textbf{36.84} & 5.26 & \textbf{42.11} & 57.14 & 78.57 & \textbf{64.29} & 78.57 \\
& Hinted & 60.00 & 72.00 & 68.00 & 80.00 & 5.26 & 31.58 & 5.26 & 31.58 & 57.14 & 78.57 & 57.14 & 78.57 \\
\midrule
\boltztwo & State-name & \textbf{60.00} & \textbf{64.00} & \textbf{74.00} & \textbf{78.00} & 21.05 & 52.63 & 26.32 & 63.16 & 50.00 & \textbf{71.43} & 57.14 & 71.43 \\
& Hinted & 58.00 & 62.00 & 70.00 & 76.00 & 21.05 & 52.63 & \textbf{31.58} & 63.16 & \textbf{57.14} & 64.29 & \textbf{64.29} & \textbf{78.57} \\
\midrule
\ofthree & State-name & 42.00 & \textbf{50.00} & 46.00 & 54.00 & 5.26 & 21.05 & 5.26 & 36.84 & 50.00 & 64.29 & 50.00 & \textbf{71.43} \\
& Hinted & 42.00 & 46.00 & \textbf{48.00} & \textbf{56.00} & 5.26 & \textbf{31.58} & 5.26 & \textbf{47.37} & 50.00 & 64.29 & 50.00 & 64.29 \\
\midrule
\esmfoldtwo & State-name & 62.00 & 72.00 & 70.00 & 76.00 & 5.26 & \textbf{36.84} & \textbf{10.53} & \textbf{42.11} & 50.00 & 64.29 & 50.00 & 64.29 \\
& Hinted & \textbf{64.00} & \textbf{74.00} & 70.00 & \textbf{78.00} & 5.26 & 26.32 & 5.26 & 31.58 & 50.00 & 64.29 & 50.00 & 64.29 \\
\bottomrule
\end{tabular*}\par
\endgroup
\vspace{8pt}
\noindent\raggedright\footnotesize\textbf{(B) Overall $83$-target aggregate and two-axis decomposition}\par\vspace{2pt}
\begingroup
\tablefont
\setlength{\tabcolsep}{3.0pt}
\renewcommand{\arraystretch}{1.18}
\begin{tabular*}{\linewidth}{@{\extracolsep{\fill}}llrrrrrrr@{}}
\toprule
& & \multicolumn{2}{c}{\textbf{Top-1 (\%, $\uparrow$)}} & \multicolumn{2}{c}{\textbf{Success@5 (\%, $\uparrow$)}} & \multicolumn{3}{c}{\textbf{Diagnostics}} \\
\cmidrule(lr){3-4}\cmidrule(lr){5-6}\cmidrule(lr){7-9}
\textbf{Backbone} & \textbf{Prompt} & \textbf{Strict} & \textbf{Relaxed} & \textbf{Strict} & \textbf{Relaxed} & \textbf{\makecell[b]{Median RMSD\\(\AA, $\downarrow$)}} & \textbf{\makecell[b]{Reasoning\\(\%, $\uparrow$)}} & \textbf{\makecell[b]{3D Realization\\(\%, $\uparrow$)}} \\
\midrule
\molone & State-name & \textbf{49.40} & \textbf{66.27} & \textbf{56.63} & \textbf{72.29} & \textbf{2.02} & \textbf{86.42} & \textbf{95.45} \\
& Hinted & 46.99 & 63.86 & 51.81 & 68.67 & 2.13 & 83.09 & 94.91 \\
\midrule
\boltztwo & State-name & 49.40 & \textbf{62.65} & 60.24 & 73.49 & \textbf{2.00} & \textbf{88.42} & 72.05 \\
& Hinted & 49.40 & 60.24 & 60.24 & 73.49 & 2.18 & 85.82 & \textbf{73.89} \\
\midrule
\ofthree & State-name & 34.94 & 45.78 & 37.35 & 53.01 & 3.08 & \textbf{81.48} & 54.56 \\
& Hinted & 34.94 & 45.78 & \textbf{38.55} & \textbf{55.42} & \textbf{2.83} & 80.64 & \textbf{57.24} \\
\midrule
\esmfoldtwo & State-name & 46.99 & \textbf{62.65} & \textbf{53.01} & \textbf{66.27} & \textbf{2.03} & \textbf{87.10} & 78.27 \\
& Hinted & \textbf{48.19} & 61.45 & 51.81 & 65.06 & 2.10 & 84.24 & \textbf{79.17} \\
\bottomrule
\end{tabular*}\par
\endgroup
\end{table}

\subsection{Multi-chain conformational switching}
\label{app:results-complex}

\Cref{tab:multichain_results} summarizes directional Top-1 accuracy, bidirectional switching, and best-of-five reachability across all $21$ multi-chain complexes ($42$ tasks) on frozen \molone (\Cref{sec:complex}). \talkfold preserves all $14/14$ unsteered baseline passes, improves directional Top-1 across every functional class, and induces bidirectional Top-1 switching primarily in homodimers (plus trimeric P2X4 and relaxed bidirectional Top-1 on heterotrimeric $\mathrm{Na^+,K^+}$-ATPase). Under the stricter non-tabulated contact-gated evaluator (\Cref{app:metrics-complex}), directional Top-1 moves from $6/42$ to $7/42$ ($0/21$ to $1/21$ bidirectional Top-1 on P2X4), confirming limited fine-grained interface contact rearrangement despite lower global RMSD.

\begin{table}[!t]
\caption{\textbf{Multi-chain conformational switching breakdown on frozen \molone.} Two-way aggregate by functional class and assembly stoichiometry (\Cref{sec:complex}): directional Top-1 accuracy ($n=42$; Base strict and relaxed counts are identical across all rows, $\uparrow$), bidirectional Top-1 induction for \talkfold ($n=21$; Base is $0/21$ across all rows, $\uparrow$), bidirectional best-of-5 reachability (strict and relaxed counts are identical across all rows, $\uparrow$), and median directional Top-1 target $\mathrm{C}_\alpha$ RMSD (\AA{}, $\downarrow$). In accuracy cells, the top line gives the percentage (\%) and the bottom line gives the count. Bold marks the best result per metric group within each row (both marked on ties; omitted when all zero).}
\label{tab:multichain_results}
\vspace{2pt}
\begingroup
\tablefont
\setlength{\tabcolsep}{2.2pt}
\renewcommand{\arraystretch}{1.28}
\begin{tabular*}{\linewidth}{@{\extracolsep{\fill}}lccccccccc@{}}
\toprule
& \multicolumn{3}{c}{\textbf{\makecell[b]{Directional\\Top-1 (\%, $\uparrow$)}}} & \multicolumn{2}{c}{\textbf{\makecell[b]{Bidirectional\\Top-1 (\%, $\uparrow$)}}} & \multicolumn{2}{c}{\textbf{\makecell[b]{Bidirectional\\Best-of-5 (\%, $\uparrow$)}}} & \multicolumn{2}{c}{\textbf{\makecell[b]{Median RMSD\\(\AA, $\downarrow$)}}} \\
\cmidrule(lr){2-4}\cmidrule(lr){5-6}\cmidrule(lr){7-8}\cmidrule(lr){9-10}
\textbf{Stratum (Pairs / Tasks)} & \textbf{Base} & \textbf{Strict} & \textbf{Relaxed} & \textbf{Strict} & \textbf{Relaxed} & \textbf{Base} & \textbf{\talkfold} & \textbf{Base} & \textbf{\talkfold} \\
\midrule
All ($21/42$) & \twoline{33.3}{14/42} & \twoline{52.4}{22/42} & \twoline{\textbf{54.8}}{\textbf{23/42}} & \twoline{23.8}{5/21} & \twoline{\textbf{28.6}}{\textbf{6/21}} & \twoline{14.3}{3/21} & \twoline{\textbf{33.3}}{\textbf{7/21}} & 3.89 & \textbf{3.42} \\
\midrule
\multicolumn{10}{@{}l}{\textbf{By functional class}} \\
Transport ($9/18$) & \twoline{38.9}{7/18} & \twoline{61.1}{11/18} & \twoline{\textbf{66.7}}{\textbf{12/18}} & \twoline{33.3}{3/9} & \twoline{\textbf{44.4}}{\textbf{4/9}} & \twoline{11.1}{1/9} & \twoline{\textbf{55.6}}{\textbf{5/9}} & 3.06 & \textbf{2.78} \\
Enzymes \& chaperones ($8/16$) & \twoline{31.2}{5/16} & \twoline{\textbf{50.0}}{\textbf{8/16}} & \twoline{\textbf{50.0}}{\textbf{8/16}} & \twoline{\textbf{25.0}}{\textbf{2/8}} & \twoline{\textbf{25.0}}{\textbf{2/8}} & \twoline{\textbf{25.0}}{\textbf{2/8}} & \twoline{\textbf{25.0}}{\textbf{2/8}} & 3.23 & \textbf{2.92} \\
Motors ($4/8$) & \twoline{25.0}{2/8} & \twoline{\textbf{37.5}}{\textbf{3/8}} & \twoline{\textbf{37.5}}{\textbf{3/8}} & \twoline{0.0}{0/4} & \twoline{0.0}{0/4} & \twoline{0.0}{0/4} & \twoline{0.0}{0/4} & 6.49 & \textbf{4.08} \\
\midrule
\multicolumn{10}{@{}l}{\textbf{By assembly stoichiometry}} \\
Homodimers ($\mathrm{A}_2$; $9/18$) & \twoline{38.9}{7/18} & \twoline{\textbf{66.7}}{\textbf{12/18}} & \twoline{\textbf{66.7}}{\textbf{12/18}} & \twoline{\textbf{44.4}}{\textbf{4/9}} & \twoline{\textbf{44.4}}{\textbf{4/9}} & \twoline{33.3}{3/9} & \twoline{\textbf{44.4}}{\textbf{4/9}} & 2.56 & \textbf{2.43} \\
Higher homomers ($\mathrm{A}_3,\mathrm{A}_6$; $3/6$) & \twoline{50.0}{3/6} & \twoline{\textbf{66.7}}{\textbf{4/6}} & \twoline{\textbf{66.7}}{\textbf{4/6}} & \twoline{\textbf{33.3}}{\textbf{1/3}} & \twoline{\textbf{33.3}}{\textbf{1/3}} & \twoline{0.0}{0/3} & \twoline{\textbf{33.3}}{\textbf{1/3}} & 3.13 & \textbf{2.84} \\
Heteromers ($2$--$8$ chains; $9/18$) & \twoline{22.2}{4/18} & \twoline{33.3}{6/18} & \twoline{\textbf{38.9}}{\textbf{7/18}} & \twoline{0.0}{0/9} & \twoline{\textbf{11.1}}{\textbf{1/9}} & \twoline{0.0}{0/9} & \twoline{\textbf{22.2}}{\textbf{2/9}} & 7.05 & \textbf{4.14} \\
\bottomrule
\end{tabular*}\par
\endgroup
\end{table}

\begin{figure}[!t]
\centering
\includegraphics[width=\linewidth]{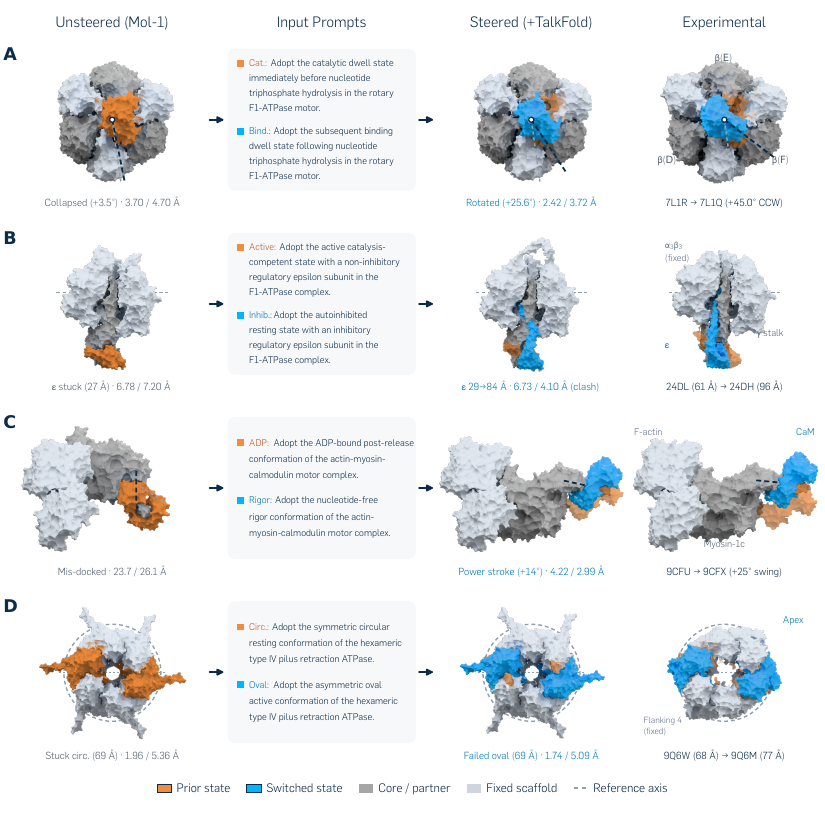}
\caption{\textbf{Conformational steering on molecular motors.}
\textbf{(A)} \emph{Bacillus} PS3 \fone. \textbf{(B)} \emph{A.\ baumannii} \fone. \textbf{(C)} Four-chain actomyosin-1c. \textbf{(D)} \emph{V.\ cholerae} PilU. Paired values report best-of-five global $\mathrm{C}_\alpha$ RMSD (\AA) of the unsteered (left) and prompt-steered (third column) predictions to each experimental state.}
\label{fig:motors_appendix}
\end{figure}

\paragraph{Per-motor diagnosis of bidirectional reachability.}
\Cref{tab:motor_diagnosis} and \Cref{fig:motors_appendix} diagnose all four molecular motors gate by gate. Without steering, \molone collapses onto one conformation in three motors and severely mis-docks four-chain actomyosin-1c. \talkfold rescues docking and drives the intended motion across three of four motors, improving directional Top-1 from $2/8$ to $3/8$, while each remaining counter-state is blocked by a distinct narrow gate: midpoint $\gamma$-shaft arrest in \emph{Bacillus} PS3 \fone, subunit fold and margin misses in \emph{A.\ baumannii} \fone, near-cutoff RMSD in ADP actomyosin-1c, and incomplete $C_6{\to}C_2$ symmetry breaking in PilU.

\begin{table}[!t]
\caption{\textbf{Per-motor bidirectional reachability diagnosis on frozen \molone.} Across the four molecular motors in \Cref{sec:complex}, Top-1 and best-of-5 global $\mathrm{C}_\alpha$ RMSD (\AA{}, $\downarrow$) are shown separately for the requested target and the other state. Minimum subunit $\mathrm{TM\text{-}score}$ ($\ge 0.70$ required) lists Top-1 on the top line and best-of-5 on the bottom line. Key Motion reports best-of-5 geometric diagnostics matching \Cref{fig:motors_appendix}. In Gate Outcome, $+0.22$\,\AA{} denotes the margin above the $4.0$\,\AA{} cutoff.}
\label{tab:motor_diagnosis}
\vspace{2pt}
\begingroup
\tablecompactfont
\setlength{\tabcolsep}{2.2pt}
\renewcommand{\arraystretch}{1.22}
\begin{NiceTabular*}{\linewidth}{@{\extracolsep{\fill}}>{\raggedright\arraybackslash}p{0.138\linewidth}lrrrrc>{\raggedright\arraybackslash}p{0.125\linewidth}>{\raggedright\arraybackslash}p{0.182\linewidth}@{}}
\toprule
& & \multicolumn{2}{c}{\textbf{\makecell[b]{Top-1 RMSD\\(\AA, $\downarrow$)}}} & \multicolumn{2}{c}{\textbf{\makecell[b]{Best-of-5 RMSD\\(\AA, $\downarrow$)}}} & & & \\
\cmidrule(lr){3-4}\cmidrule(lr){5-6}
\textbf{Target State} & \textbf{Method} & \textbf{Target} & \textbf{Other} & \textbf{Target} & \textbf{Other} & \textbf{\makecell[b]{Min.\ TM\\($\uparrow$)}} & \textbf{Key Motion} & \textbf{Gate Outcome} \\
\midrule
\multicolumn{9}{@{}l}{\textbf{\emph{Bacillus} PS3 \fone\ $\beta\mathrm{E190D}$ (7L1R $\leftrightarrow$ 7L1Q; $3{,}455$ tokens; inter-state global RMSD $4.05$\,\AA)}} \\
$\to$7L1R (Catalytic) & Base & 3.96 & 4.96 & 3.70 & 4.70 & \twoline{0.796}{0.804} & $\gamma$ $+3.5^\circ$ & \textbf{Pass (strict)} \\
\rowcolor{rowhl}& \talkfold & 3.82 & 4.79 & 2.42 & 4.65 & \twoline{0.816}{0.950} & $\gamma$ $-3.5^\circ$ & \textbf{Pass (5/5 strict)} \\
$\to$7L1Q ($+45^\circ$) & Base & 4.96 & 3.96 & 4.70 & 3.70 & \twoline{0.878}{0.884} & $\gamma$ $+3.5^\circ$ & Fail (closer to other, RMSD $>4.0$) \\
\rowcolor{rowhl}& \talkfold & 3.96 & 3.73 & 3.72 & 3.63 & \twoline{0.898}{0.911} & $\gamma$ $+25.6^\circ$$^\S$ & Fail (closer to other; $0.09$\,\AA\ best-of-5)$^\dagger$ \\
\midrule
\multicolumn{9}{@{}l}{\textbf{\emph{A.\ baumannii} \fone\ (24DL $\leftrightarrow$ 24DH; $3{,}362$ tokens; inter-state global RMSD $6.09$\,\AA)}} \\
$\to$24DL ($\varepsilon\,61$\,\AA) & Base & 6.84 & 7.35 & 6.78 & 7.40 & \twoline{0.120}{0.123} & $\varepsilon$ $27$\,\AA & Fail ($\mathrm{TM}_\varepsilon$, RMSD $>4.0$) \\
\rowcolor{rowhl}& \talkfold & 6.84 & 7.23 & 6.73 & 6.90 & \twoline{0.120}{0.122} & $\varepsilon$ $29$\,\AA\ ($2$ clauses) & Fail ($\mathrm{TM}_\varepsilon$, RMSD $>4.0$) \\
$\to$24DH ($\varepsilon\,96$\,\AA) & Base & 7.35 & 6.84 & 7.20 & 6.85 & \twoline{0.123}{0.123} & $\varepsilon$ $27$\,\AA & Fail ($\mathrm{TM}_\varepsilon$, RMSD $>4.0$) \\
\rowcolor{rowhl}& \talkfold & 4.21 & 5.78 & 4.10 & 6.29 & \twoline{0.614}{0.562} & $\varepsilon$ $27{\to}84$\,\AA & Fail ($\mathrm{TM}_\varepsilon$, RMSD, best-of-5 clash)$^\ddagger$ \\
\midrule
\multicolumn{9}{@{}l}{\textbf{4-chain actomyosin-1c (9CFU $\leftrightarrow$ 9CFX; $1{,}691$ tokens; inter-state global RMSD $5.78$\,\AA)}} \\
$\to$9CFU ($0^\circ$ ref.) & Base & 29.02 & 31.32 & 23.68 & 26.12 & \twoline{0.455}{0.564} & mis-docked & Fail (mis-docked, TM, RMSD) \\
\rowcolor{rowhl}& \talkfold & 5.46 & 4.91 & 4.22 & 5.41 & \twoline{0.907}{0.927} & docked ($+7^\circ$) & Fail (Top-1 other/RMSD; best-of-5 $+0.22$\,\AA) \\
$\to$9CFX ($+25^\circ$) & Base & 31.32 & 29.02 & 26.12 & 23.68 & \twoline{0.459}{0.559} & mis-docked & Fail (mis-docked, TM, RMSD) \\
\rowcolor{rowhl}& \talkfold & 3.93 & 6.26 & 2.99 & 5.60 & \twoline{0.932}{0.935} & lever $+21^\circ$ ($+14^\circ$)$^\S$ & \textbf{Pass (strict)} \\
\midrule
\multicolumn{9}{@{}l}{\textbf{\emph{V.\ cholerae} PilU hexamer (9Q6W $\leftrightarrow$ 9Q6M; $2{,}316$ tokens; inter-state global RMSD $4.64$\,\AA)}} \\
$\to$9Q6W ($68$\,\AA) & Base & 2.91 & 6.13 & 1.96 & 5.36 & \twoline{0.957}{0.968} & apex $69$\,\AA & \textbf{Pass (strict)} \\
\rowcolor{rowhl}& \talkfold & 2.50 & 5.77 & 1.74 & 5.20 & \twoline{0.956}{0.968} & apex $68$\,\AA & \textbf{Pass (strict)} \\
$\to$9Q6M ($77$\,\AA) & Base & 6.13 & 2.91 & 5.36 & 1.97 & \twoline{0.906}{0.924} & apex $69$\,\AA & Fail (closer to other, RMSD $>4.0$) \\
\rowcolor{rowhl}& \talkfold & 6.08 & 3.20 & 5.09 & 1.89 & \twoline{0.901}{0.929} & apex $69$\,\AA & Fail (closer to other, RMSD $>4.0$; $C_6{\to}C_2$) \\
\bottomrule
\end{NiceTabular*}\par
\endgroup
\vspace{2pt}
\noindent\raggedright\scriptsize All non-mis-docked Top-1 and best-of-5 selections pass the steric clash gate except \talkfold\ \emph{A.\ baumannii} \fone\ $\to$24DH best-of-5$^\ddagger$. $^\dagger$Midpoint arrest leaves 7L1Q $0.09$\,\AA{} closer to 7L1R in best-of-5 ($3.63$ vs.\ $3.72$\,\AA{}) and $0.23$\,\AA{} closer at Top-1 ($3.73$ vs.\ $3.96$\,\AA{}). $^\ddagger$Top-1 is clash-free; best-of-5 has $6$ non-bonded $\mathrm{C}_\alpha{<}2.0$\,\AA{} pairs ($0.89\%{<}3.0$\,\AA{}). Global RMSD exceeds $4.00$\,\AA{} by $0.21$\,\AA{} (Top-1) and $0.10$\,\AA{} (best-of-5). $^\S$All \fone\ $\gamma$ angles are signed axial rotations relative to experimental 7L1R ($0^\circ$, CCW; 7L1Q is $+45.0^\circ$, and differential $\to$7L1R to $\to$7L1Q rotation is $+29.0^\circ$ CCW). For actomyosin-1c, signed in-plane lever swing between paired steered states ($\to$9CFX vs.\ $\to$9CFU) is $+14^\circ$.
\end{table}

\FloatBarrier
\subsection{Partial binding-site structure prediction}
\label{app:results-binding}

\Cref{tab:foldbench_results} reports full \foldbench results under official DockQ~v2.1.3 (FB-AbAg, FB-PP) and OpenStructure~2.12.0 joint success (FB-PL; two \esmfoldtwo atom-mismatch targets count as failures on the full denominator). \talkfold improves Top-1 pass rates over unsteered baselines on $10/12$ backbone--track pairs, ties the remaining $2/12$, and improves Medium and High DockQ tiers across most backbone--track pairs. On FB-AbAg, \talkfold preserves all unsteered passes on \ofthree and \esmfoldtwo ($27/27$ and $39/39$) and nearly all on \molone ($46/47$) and \boltztwo ($21/23$), while keeping \molone Top-1 clashes low ($1.64\%$ versus $3.28\%$ for Base and $6.56\%$ for \texttt{+Constraint}). On the $n=60$ epitope coverage sweep (\panelref{fig:binding}{b}), \talkfold recovers more full-site contacts than native conditioning at sparse-to-low coverage ($10$--$30\%$) before trailing at higher coverage ($60$--$100\%$).

\begin{table}[!t]
\caption{\textbf{Full \foldbench binding-site prediction results.} For antibody--antigen (AbAg, $n=61$) and protein--protein (PP, $n=35$) prediction, Accept, Medium, and High denote official DockQ~v2.1.3 $\ge 0.23$, $\ge 0.49$, and $\ge 0.80$. Protein--ligand (PL, $n=120$) success requires OpenStructure~2.12.0 symmetry-aware ligand $\mathrm{RMSD}<2.0$\,\AA{} and $\mathrm{lDDT\text{-}PLI}>0.80$ (two \esmfoldtwo atom-mismatch targets count as failures). Across $5{\times}5$ ($25$) samples generated from one steering specification per target (\Cref{sec:binding}, \Cref{app:optimization}), each cell reports the Top-1 pass rate selected across all $25$ samples (\%, with changes relative to the unsteered backbone denoted by $\uparrow$/$\downarrow$ and ties by $0.00$). Bold marks the best result per column within each backbone block (both marked on ties).}
\label{tab:foldbench_results}
\vspace{2pt}
\begingroup
\tablefont
\setlength{\tabcolsep}{2.4pt}
\renewcommand{\arraystretch}{1.18}
\begin{NiceTabular*}{\linewidth}{@{\extracolsep{\fill}}lccccccc@{}}
\toprule
& \multicolumn{3}{c}{\textbf{AbAg ($n=61$)}} & \textbf{PL ($n=120$)} & \multicolumn{3}{c}{\textbf{PP ($n=35$)}} \\
\cmidrule(lr){2-4}\cmidrule(lr){5-5}\cmidrule(lr){6-8}
\textbf{Model} & \textbf{Accept} & \textbf{Medium} & \textbf{High} & \textbf{Success} & \textbf{Accept} & \textbf{Medium} & \textbf{High} \\
\midrule
\molone & \fbbase{77.05} & \fbbase{\textbf{72.13}} & \fbbase{\textbf{50.82}} & \fbbase{61.67} & \fbbase{77.14} & \fbbase{71.43} & \fbbase{34.29} \\
\hspace{0.6em}$+$Constraint & \fbcell{75.41}{$\downarrow$\,1.64} & \fbcell{70.49}{$\downarrow$\,1.64} & \fbcell{49.18}{$\downarrow$\,1.64} & \fbcell{\textbf{64.17}}{$\uparrow$\,2.50} & \fbcell{\textbf{82.86}}{$\uparrow$\,5.71} & \fbcell{\textbf{77.14}}{$\uparrow$\,5.71} & \fbcell{\textbf{48.57}}{$\uparrow$\,14.29} \\
\rowcolor{rowhl}\hspace{0.6em}$+$\talkfold & \fbcell{\textbf{78.69}}{$\uparrow$\,1.64} & \fbcell{\textbf{72.13}}{0.00} & \fbcell{45.90}{$\downarrow$\,4.92} & \fbcell{\textbf{64.17}}{$\uparrow$\,2.50} & \fbcell{77.14}{0.00} & \fbcell{68.57}{$\downarrow$\,2.86} & \fbcell{40.00}{$\uparrow$\,5.71} \\
\midrule
\boltztwo & \fbbase{37.70} & \fbbase{22.95} & \fbbase{8.20} & \fbbase{56.67} & \fbbase{71.43} & \fbbase{65.71} & \fbbase{34.29} \\
\hspace{0.6em}$+$Constraint & \fbcell{\textbf{50.82}}{$\uparrow$\,13.11} & \fbcell{\textbf{32.79}}{$\uparrow$\,9.84} & \fbcell{\textbf{11.48}}{$\uparrow$\,3.28} & \fbcell{58.33}{$\uparrow$\,1.67} & \fbcell{\textbf{74.29}}{$\uparrow$\,2.86} & \fbcell{\textbf{68.57}}{$\uparrow$\,2.86} & \fbcell{34.29}{0.00} \\
\rowcolor{rowhl}\hspace{0.6em}$+$\talkfold & \fbcell{44.26}{$\uparrow$\,6.56} & \fbcell{31.15}{$\uparrow$\,8.20} & \fbcell{9.84}{$\uparrow$\,1.64} & \fbcell{\textbf{59.17}}{$\uparrow$\,2.50} & \fbcell{\textbf{74.29}}{$\uparrow$\,2.86} & \fbcell{\textbf{68.57}}{$\uparrow$\,2.86} & \fbcell{\textbf{37.14}}{$\uparrow$\,2.86} \\
\midrule
\ofthree & \fbbase{44.26} & \fbbase{34.43} & \fbbase{\textbf{14.75}} & \fbbase{44.17} & \fbbase{74.29} & \fbbase{62.86} & \fbbase{40.00} \\
\rowcolor{rowhl}\hspace{0.6em}$+$\talkfold & \fbcell{\textbf{57.38}}{$\uparrow$\,13.11} & \fbcell{\textbf{39.34}}{$\uparrow$\,4.92} & \fbcell{11.48}{$\downarrow$\,3.28} & \fbcell{\textbf{47.50}}{$\uparrow$\,3.33} & \fbcell{\textbf{77.14}}{$\uparrow$\,2.86} & \fbcell{\textbf{68.57}}{$\uparrow$\,5.71} & \fbcell{\textbf{42.86}}{$\uparrow$\,2.86} \\
\midrule
\esmfoldtwo & \fbbase{63.93} & \fbbase{55.74} & \fbbase{29.51} & \fbbase{\textbf{55.83}} & \fbbase{80.00} & \fbbase{71.43} & \fbbase{37.14} \\
\rowcolor{rowhl}\hspace{0.6em}$+$\talkfold & \fbcell{\textbf{70.49}}{$\uparrow$\,6.56} & \fbcell{\textbf{60.66}}{$\uparrow$\,4.92} & \fbcell{\textbf{32.79}}{$\uparrow$\,3.28} & \fbcell{\textbf{55.83}}{0.00} & \fbcell{\textbf{85.71}}{$\uparrow$\,5.71} & \fbcell{\textbf{80.00}}{$\uparrow$\,8.57} & \fbcell{\textbf{42.86}}{$\uparrow$\,5.71} \\
\bottomrule
\end{NiceTabular*}\par
\endgroup
\end{table}

\subsection{Fine-grained control and scaling breakdowns}
\label{app:results-ablation}

\paragraph{Continuous and counterfactual GPCR steering.}
Across the $150$ sweep conditions ($n=30$ Class~A GPCRs; \panelref{fig:ablations}{a--c}), the LLM selects the conserved 3.50--6.30 ionic-lock pair in $144/150$ conditions ($96.0\%$) and tracks prompted distances linearly (mean within-receptor Pearson $r=0.935$, $99.6\%$ geometric validity). Under the counterfactual $25$\,\AA{} prompt ($30/30$ targeting 3.50--6.30), optimization saturates \molone's overflow distogram bin ($>21.6875$\,\AA{}) while realized 3D opening plateaus near the natural active-state mean ($\approx 16$\,\AA{}, $93.3\%$ valid). On CCR5, six-state steering yields a monotonic $0^\circ\to +26^\circ$ outward TM6 swing while preserving its $7$TM core ($0.32$--$1.04$\,\AA{} RMSD, $100\%$ valid).

\begin{figure}[!t]
\centering
\begingroup
\sbox0{\includegraphics[width=.40\linewidth]{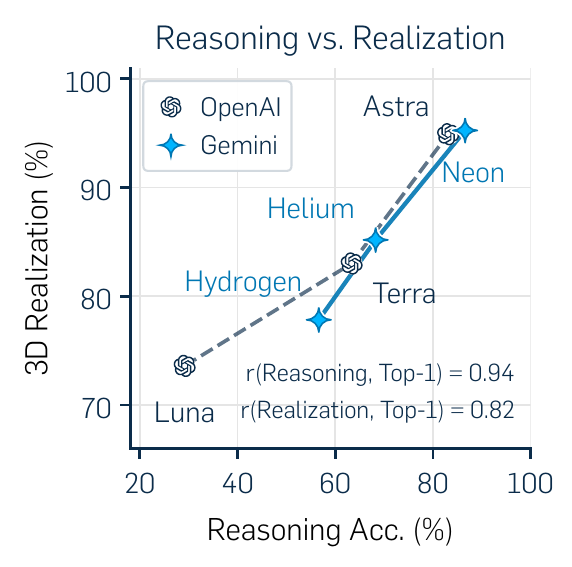}}%
\sbox2{\includegraphics[height=\ht0]{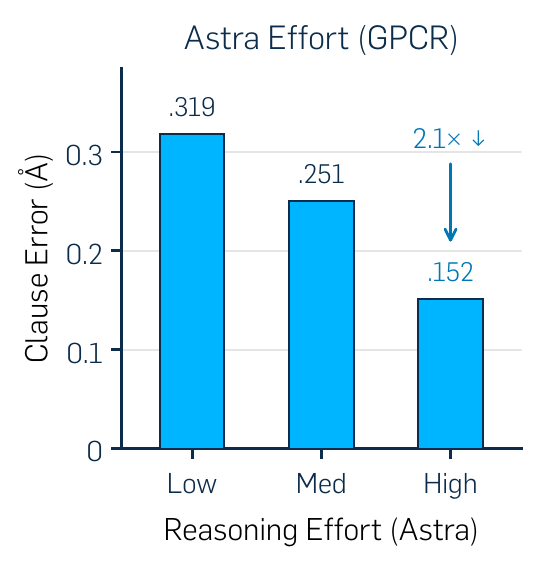}}%
\begin{minipage}[t]{\wd0}
  \raggedright{\sffamily\small\textbf{A}}\\[1.5pt]
  \usebox0
\end{minipage}\hspace{1.2em}%
\begin{minipage}[t]{\wd2}
  \raggedright{\sffamily\small\textbf{B}}\\[1.5pt]
  \usebox2
\end{minipage}
\endgroup
\caption{\textbf{Two-axis LLM scaling and single-model reasoning effort.}
\textbf{(A)} Target-consistent specification rate (reasoning accuracy) versus Top-1 3D clause satisfaction (3D realization) across six LLMs on the monomer benchmark ($n=83$, \molone).
\textbf{(B)} Mean GPCR clause distance error (\AA) across low, medium, and high reasoning effort on fixed GPT-6.3 Astra ($n=50$).}
\label{fig:llm2axis}
\end{figure}

\paragraph{Scaling across LLMs and reasoning effort.}
\Cref{tab:llm_scaling} reports scaling across six OpenAI and Gemini models and across low, medium, and high reasoning effort on fixed GPT-6.3 Astra ($n=83$, frozen \molone). Both reasoning accuracy and 3D realization correlate strongly with strict Top-1 across the six models (Pearson $r=0.94$ and $r=0.82$; \panelref{fig:llm2axis}{a}). Raising effort from low to high scales mean reasoning tokens ($27.1\times$), inner Python calls ($3.5\times$), and latency ($4.3\times$), monotonically increasing overall accuracy and halving GPCR clause distance error (\panelref{fig:llm2axis}{b}). Under the mechanism-hinted kinase prompt, extra compute slightly increases over-specified activation-loop clauses, consistent with the bare-prompt effect in \Cref{tab:prompt_abstraction}.

\begin{table}[!t]
\caption{\textbf{Language-model and reasoning-effort scaling on frozen \molone.} Across $5{\times}5$ ($25$) samples under nested strict criteria ($n=83$; \Cref{sec:ablation}), using the fixed mechanism-hinted family prompts (\Cref{tab:prompts}), columns report per-family strict Top-1 (\%, $\uparrow$), overall strict Top-1, relaxed Top-1, and confidence-ranked strict $\mathrm{success@5}$ across all $25$ poses (\%, $\uparrow$), reasoning accuracy (target-consistent specification rate across steered seeds, \%, $\uparrow$), 3D realization (Top-1 clause satisfaction across steered seeds, \%, $\uparrow$), and mean all-turn tokens per LLM call (thousands). Bold marks the best \talkfold row per accuracy or diagnostic column (excluding token counts; omitted when more than three rows tie).}
\label{tab:llm_scaling}
\vspace{2pt}
\begingroup
\tablefont
\setlength{\tabcolsep}{2.0pt}
\renewcommand{\arraystretch}{1.18}
\begin{tabular*}{\linewidth}{@{\extracolsep{\fill}}lrrrrrrrrr@{}}
\toprule
& \multicolumn{3}{c}{\textbf{Per-Family Strict Top-1 (\%, $\uparrow$)}} & \multicolumn{3}{c}{\textbf{Overall ($n=83$, \%, $\uparrow$)}} & \multicolumn{3}{c}{\textbf{Diagnostics}} \\
\cmidrule(lr){2-4}\cmidrule(lr){5-7}\cmidrule(lr){8-10}
\textbf{Model / Effort} & \textbf{GPCR} & \textbf{Kinase} & \textbf{Transporter} & \textbf{\makecell[b]{Strict\\Top-1}} & \textbf{\makecell[b]{Relaxed\\Top-1}} & \textbf{\makecell[b]{Strict\\Success@5}} & \textbf{\makecell[b]{Reasoning\\(\%, $\uparrow$)}} & \textbf{\makecell[b]{Realization\\(\%, $\uparrow$)}} & \textbf{\makecell[b]{Tokens\\($k$)}} \\
\midrule
Base (\molone) & 4.00 & 10.53 & 28.57 & 9.64 & 14.46 & 12.05 & --- & --- & --- \\
\confornet (trained) & 50.00 & 10.53 & 35.71 & 38.55 & 43.37 & 46.99 & --- & --- & --- \\
\midrule
GPT-6 Luna & 12.00 & 0.00 & 14.29 & 9.64 & 21.69 & 16.87 & 29.16 & 73.60 & 167.7 \\
GPT-6.1 Terra & 56.00 & 5.26 & 42.86 & 42.17 & 56.63 & 51.81 & 63.35 & 83.02 & 153.4 \\
GPT-6.3 Astra & 60.00 & 5.26 & \textbf{57.14} & 46.99 & 63.86 & 51.81 & 83.09 & 94.91 & 220.7 \\
\midrule
Gemini Hydrogen & 42.00 & 5.26 & 50.00 & 34.94 & 44.58 & 45.78 & 56.62 & 77.84 & 423.1 \\
Gemini Helium & 48.00 & 5.26 & 50.00 & 38.55 & 50.60 & 49.40 & 68.26 & 85.19 & 495.1 \\
Gemini Neon & \textbf{62.00} & 5.26 & 35.71 & 44.58 & 57.83 & \textbf{56.63} & \textbf{86.58} & 95.26 & 651.8 \\
\midrule
GPT-6.3 Astra (low) & 60.00 & 5.26 & 50.00 & 45.78 & 63.86 & 51.81 & 80.84 & 93.10 & 112.9 \\
GPT-6.3 Astra (medium) & 60.00 & 5.26 & \textbf{57.14} & 46.99 & 63.86 & 51.81 & 83.09 & 94.91 & 220.7 \\
GPT-6.3 Astra (high) & \textbf{62.00} & 5.26 & \textbf{57.14} & \textbf{48.19} & \textbf{65.06} & \textbf{56.63} & 85.29 & \textbf{95.64} & 725.6 \\
\bottomrule
\end{tabular*}\par
\endgroup
\end{table}

\paragraph{Few-shot family-exemplar prompting.}
\Cref{tab:gpcr_nshot} reports accuracy, TM6 RMSD, and clause-error statistics across $0$--$5$ active-state exemplars ($n=45$, frozen \molone). Adding Class~A exemplars sharply lowers clause error and raises strict accuracy to a $3$-shot peak on both the full cohort and Class~A receptors, while reducing Top-1 TM6 RMSD across $1$--$5$ shots. Adding structurally distinct Class~B exemplars at $5$-shot partially recovers non-Class-A accuracy ($20\%\to 40\%$) relative to Class-A-only prompts.

\begin{table}[!t]
\caption{\textbf{Few-shot family-exemplar prompting on active GPCRs.} Across $5{\times}5$ ($25$) samples on frozen \molone ($n=45$; \Cref{sec:ablation}), using the mechanism-hinted GPCR prompt (\Cref{tab:prompts}), columns report nested strict Top-1 and confidence-ranked strict $\mathrm{success@5}$ across all $25$ poses (\%, $\uparrow$), Top-1 median and mean TM6 RMSD (\AA{}, $\downarrow$), and mean LLM clause distance error (\AA{}, $\downarrow$) across $5$ LLM calls per target ($225$ calls per condition). Bold marks the best value per column within each cohort block.}
\label{tab:gpcr_nshot}
\vspace{2pt}
\begingroup
\tablefont
\setlength{\tabcolsep}{3.0pt}
\renewcommand{\arraystretch}{1.18}
\begin{tabular*}{\linewidth}{@{\extracolsep{\fill}}lrrrrr@{}}
\toprule
\textbf{Cohort / Condition} & \textbf{\makecell[b]{Strict Top-1\\(\%, $\uparrow$)}} & \textbf{\makecell[b]{Strict Success@5\\(\%, $\uparrow$)}} & \textbf{\makecell[b]{Median RMSD\\(\AA, $\downarrow$)}} & \textbf{\makecell[b]{Mean RMSD\\(\AA, $\downarrow$)}} & \textbf{\makecell[b]{Clause Error\\(\AA, $\downarrow$)}} \\
\midrule
\multicolumn{6}{@{}l}{\textbf{All non-overlapping GPCRs ($n=45$)}} \\
\confornet (1-shot trained) & 46.67 & 55.56 & 1.940 & 2.639 & --- \\
\talkfold $0$-shot & 57.78 & 66.67 & 1.858 & 2.106 & 0.231 \\
\talkfold $1$-shot (OPRK) & 66.67 & 68.89 & \textbf{1.448} & 1.787 & 0.043 \\
\talkfold $3$-shot ($+\text{MC4R, C5AR1}$) & \textbf{75.56} & \textbf{77.78} & 1.516 & 1.782 & \textbf{0.022} \\
\talkfold $5$-shot ($+\text{CRFR1, AGRG3}$) & 71.11 & 71.11 & 1.450 & \textbf{1.773} & 0.044 \\
\midrule
\multicolumn{6}{@{}l}{\textbf{Class~A ($n=40$)}} \\
\talkfold $0$-shot & 57.50 & 67.50 & 1.859 & 2.099 & --- \\
\talkfold $1$-shot ($1$ Class~A) & 72.50 & 75.00 & 1.392 & \textbf{1.694} & --- \\
\talkfold $3$-shot ($3$ Class~A) & \textbf{82.50} & \textbf{82.50} & \textbf{1.387} & 1.702 & --- \\
\talkfold $5$-shot ($3$ Class~A + $2$ Class~B) & 75.00 & 75.00 & 1.422 & 1.699 & --- \\
\midrule
\multicolumn{6}{@{}l}{\textbf{Non-Class-A ($n=5$: GLP1R, CALRL, AGRE5, FZD7, SMO)}} \\
\talkfold $0$-shot & \textbf{60.00} & \textbf{60.00} & \textbf{1.650} & \textbf{2.158} & --- \\
\talkfold $1$-shot (Class~A only) & 20.00 & 20.00 & 2.719 & 2.535 & --- \\
\talkfold $3$-shot (Class~A only) & 20.00 & 40.00 & 2.526 & 2.420 & --- \\
\talkfold $5$-shot ($+\text{Class~B1/B2}$) & 40.00 & 40.00 & 2.314 & 2.364 & --- \\
\bottomrule
\end{tabular*}\par
\endgroup
\end{table}

\FloatBarrier

\section{Implementation and inference details}
\label{app:optimization}

\subsection{Environment, optimization, and sampling protocols}

\paragraph{Interactive Python environment and schema validation.}
For each token pair, we provide the expected distance, contact probability, and entropy of the predicted distogram alongside the coordinates and per-token confidence scores of the initial prediction. Comparing distogram statistics with initial coordinates lets the LLM detect pairs that remain separated in the sampled structure despite appreciable predicted contact probability. The LLM operates for a fixed maximum of $6$ rounds ($8$ rounds in the \foldbench runner) inside an isolated workspace with zero internet access and scientific Python libraries (NumPy, SciPy, and Biotite \citep{kunzmann2018biotite}), without re-running the co-folding model during the reasoning loop; pair-representation optimization and structure generation run only after the LLM completes its self-verification and signals \texttt{DONE} (skipping optimization on empty clause sets or runs exceeding the round cap without a valid specification). After each round, we perform schema-only validation---checking 0-based token index bounds and finite 64-bin log-preferences ($\log w(b)\le 0$, $\max_b\log w(b)=0$)---and return neutral clause-count and mask-fraction summary statistics without domain heuristics. Non-zero log-preferences are normalized to $\max_b\log w(b)=0$, clipped to $[-50,0]$, and uniform-preference clauses are filtered out prior to optimization. The global system prompt and case input template appear in \Cref{app:prompt}.

\paragraph{Pair-representation optimization.}
In \Cref{eq:block-lowrank}, each channel $d\in\{1,\dots,D\}$ uses the symmetric low-rank parameterization $\Delta Z^{(d)}=\tfrac{1}{2}(U_d V_d^\top + V_d U_d^\top)$ with factors $U_d,V_d\in\mathbb{R}^{N\times r}$ and rank $r=8$. For inter-chain clauses, the shared symmetric binary mask $M$ enables updates across the targeted chain-pair block; within a chain, $M$ updates only rows and columns of intra-chain clause tokens and flexible residues. We initialize entries of $U_d$ independently from $\mathcal{N}(0, 10^{-6})$ (standard deviation $10^{-3}$) and set $V_d=0$, ensuring $Z_{\mathrm{in}}=Z_{\mathrm{pre}}$ at initialization. Across all models and tasks, we optimize $U_d,V_d$ for $40$ steps of Adam \citep{kingma2015adam} with an initial learning rate of $0.03$, cosine decay to $0.003$, gradient-norm clipping at $1.0$, and restoration of the lowest-loss step (evaluating pre-step parameters across monomers and \foldbench; multi-chain switching restores parameters immediately after the lowest-loss Adam step). Over the clause set $\mathcal{C}$ with anchor $i_c$, partner set $B_c$, and preference profile $w_c$, we minimize
\begin{equation*}
 \mathcal{L}=\frac{1}{|\mathcal{C}|}\sum_{c\in\mathcal{C}}\ell_c,\qquad
 \ell_c=\begin{cases}
 \ell_{i_c j}(w_c) & \text{for \emph{pair}, } B_c=\{j\},\\
 \operatorname{smoothmin}_{j\in B_c}\,\ell_{i_c j}(w_c) & \text{for \emph{exists}},\\
 \max_{j\in B_c}\,\ell_{i_c j}(w_c) & \text{for \emph{forall}},
 \end{cases}
\end{equation*}
where $\ell_{ij}(w)$ is defined in \Cref{eq:clause-loss} and the clamped smooth minimum is
\begin{equation*}
 \operatorname{smoothmin}_{j\in B_c} \ell_{i_c j}(w_c)
 =\max\left\{0,-\frac{1}{\beta}\log\sum_{j\in B_c}
      \exp\!\left(-\beta \ell_{i_c j}(w_c)\right)\right\},\qquad \beta=4.
\end{equation*}
For a single partner, all three operators reduce to the same loss; with multiple candidates, \emph{exists} favors the lowest-loss partner while \emph{forall} penalizes the highest-loss partner.

\paragraph{Sampling, selection, and baseline protocols.}
We evaluate four frozen checkpoints---\molone, \boltztwo, \ofthree-preview2, and \esmfoldtwo~v1---with structural templates disabled across all tasks (monomers, multi-chain switching, \foldbench, and continuous or counterfactual GPCR steering). Monomer switching and continuous or counterfactual GPCR steering use single trunk recycling (matching \confornet), whereas multi-chain switching and \foldbench use default $20$ recycles; default MSAs are used throughout (including ColabFold MSAs up to $2{,}049$ sequences in \esmfoldtwo, which lacks a structural template embedder). We use GPT-6.3 Astra at default medium reasoning effort across all main experiments (evaluating low and high effort in \Cref{sec:ablation}). In \Cref{sec:state} and the scaling and few-shot evaluations in \Cref{sec:ablation}, each evaluated LLM (GPT-6.3 Astra by default) makes five independent LLM calls per target (one per seed, inspecting the initial structure and distogram from the same pair representations subsequently optimized) followed by five diffusion samples per seed ($25$ total). We also evaluate two training-free $25$-sample baselines in \Cref{sec:state}: centroid-template conditioning (supplying the family's target-state centroid structure as a template across five seeds $\times$ five samples; unavailable for template-free \esmfoldtwo) and \textsc{ConforMix} \citep{richman2025conformix} (five evenly spaced target-RMSD guidance levels---$2.5$, $6.5$, $10.5$, $14.5$, and $18.5$\,\AA{}---$\times$ five samples).

In \Cref{sec:complex}, Astra makes one LLM call per directional task across all $21$ complexes (including canonical \fone\ in the bidirectional benchmark) and we generate five diffusion samples per direction (one seed), selecting Top-1 by \molone ranking score; unsteered \molone reuses the same five predictions for both directions. In \Cref{fig:multichain}, paired steered global $\mathrm{C}_\alpha$ RMSD values report the two separately steered directional Top-1 predictions across all four complexes (passing strict Top-1 bidirectionally on PaMsbA and glucokinase-1, relaxed Top-1 bidirectionally on $\mathrm{Na^+,K^+}$-ATPase, and strict Top-1 on rigor $4$-chain actomyosin-1c). \Cref{fig:abstract} illustrates quaternary cage assembly on dodecameric \emph{A.\ thaliana} Hsp21 (PDB~7BZW; \citealp{yu2021hsp21}; standalone run on frozen \molone, selecting the highest raw ipTM pose out of five samples) and rotary shaft switching on holo \fone (PDB~7L1R$\leftrightarrow$7L1Q; \citealp{sobti2021six}; matched to the bidirectional benchmark run in \Cref{app:results-complex} and \panelref{fig:motors_appendix}{a}). For Hsp21 ($12$ chains, $2{,}484$ tokens), \talkfold steers unsteered \molone's $4$-chain-ring assembly ($23.58$\,\AA{} symmetry-matched global $\mathrm{C}_\alpha$ RMSD over all $1{,}212$ resolved positions, residues $107$--$207$) into the native tetrahedral $3$-chain-ring cage ($3.05$\,\AA{}; unresolved flexible N-terminal regions are omitted for display). For \fone, \Cref{fig:abstract} displays the best-of-five predictions from the parity-input bidirectional benchmark (omitting cleaved $\mathrm{P_i}$ across dwells; all $\gamma$-shaft angles are measured relative to experimental PDB~7L1R $=0^\circ$, CCW: $+3.5^\circ$ unsteered, $-3.5^\circ$ catalytic-dwell steered, and $+25.6^\circ$ binding-dwell steered versus $+45.0^\circ$ experimental PDB~7L1Q, with $+29.0^\circ$ differential rotation between steered dwells).

In \Cref{sec:binding} (including the $n=60$ AbAg epitope coverage sweep in \panelref{fig:binding}{b}), Astra makes one LLM call per target and condition from one initial prediction and distogram (\texttt{seed\,=\,42}); we then optimize pair representations with that single specification across five random seeds ($\times$ five diffusion samples $=25$ total). In continuous and counterfactual GPCR steering (\Cref{sec:ablation}), Astra makes one LLM call per condition and we generate five diffusion samples (one seed). Across all $25$-sample settings (\Cref{sec:state,sec:binding,sec:ablation}), we rank all $25$ predictions by each model's native ranking score for Top-1 selection across all $25$ samples, and additionally report confidence-ranked $\mathrm{success@5}$ on conformational switching (\Cref{sec:state,sec:ablation}; matching $5$ channel-wise affine \confornet adapters trained per family and backbone on pre-trunk pair representations $\times 5$ samples each for monomer switching).

\clearpage
\subsection{Global system prompt}
\label{app:prompt}

We use a single, task-agnostic global system prompt across all benchmarks, co-folding backbones, and language models without task-specific prompt engineering. Only the outer-round cap \mbox{\pvar{max\_turns}} ($6$ by default; $8$ on \foldbench), the anonymized case header, and the instruction \pvar{user\_prompt} vary at runtime. Anonymized reference-pose paths in \texttt{examples/} are appended solely in the few-shot ablation (\Cref{sec:ablation}). Below we reproduce the full global system prompt and template, followed by an instantiated GPCR example for the active adenosine $\mathrm{A}_{2\mathrm{A}}$ receptor (AA2AR; \Cref{sec:state}).

\begin{promptbox}[fontupper=\fontsize{8pt}{9.2pt}\selectfont\raggedright, fontlower=\fontsize{8pt}{9.2pt}\selectfont\raggedright, top=4pt, bottom=4pt, before skip=5pt, after skip=5pt]{Global system prompt and task input template}
\setlength{\parskip}{1.5pt}
You are a structural biophysicist steering a frozen co-folding model via its 64-bin distogram.

\smallskip
\textbf{WORKSPACE \& EXECUTION} (isolated directory \texttt{.}, up to \mbox{\pvar{max\_turns}} outer rounds; stop when \texttt{edit.json} is \texttt{VALID} and you reply \texttt{DONE} on its own line, or after \mbox{\pvar{max\_turns}} rounds; co-folding runs once after you finish):
\begin{itemize}[leftmargin=1.4em,itemsep=1pt,topsep=1.5pt,parsep=0pt]
  \item Inputs (unsteered initial prediction only, no ground truth) in \texttt{.}:
  \begin{itemize}[leftmargin=1.4em,itemsep=0.5pt,topsep=1pt,parsep=0pt]
    \item \texttt{task.json}: {\scriptsize\texttt{\{"case\_id",\allowbreak\ "chains":\ [\{"chain\_label",\allowbreak\ "entity\_type",\allowbreak\ "n\_tokens",\allowbreak\ "slice",\allowbreak\ ...\}],\allowbreak\ "length":\ L,\allowbreak\ "instruction":\ u\}}}
    \item \texttt{x0.npz}: \texttt{coords\_ca} \texttt{(L, 3)}, \texttt{coords\_cb} \texttt{(L, 3)}, \texttt{plddt} \texttt{(L,)} (0-100 scale)
    \item \texttt{di0.npz}: \texttt{expected\_dist} \texttt{(L, L)}, \texttt{entropy\_norm} \texttt{(L, L)}, \texttt{p\_contact\_8a} \texttt{(L, L)}, \texttt{bin\_edges} \texttt{(65,)}, \texttt{bin\_centers} \texttt{(64,)}
    \item \texttt{b0.cif}: unsteered initial 3D structure (\texttt{X\_0})
  \end{itemize}
  \item Indexing \& units: \texttt{slice: [start, end)} and all indices in \texttt{edit.json} (\texttt{anchor}, \texttt{partners}, \texttt{free\_residues}) are \textbf{0-based global token indices} (\texttt{0..L-1}, distances in \AA{}). \texttt{b0.cif} \texttt{res\_id} and residue numbers in \texttt{u} are \textbf{1-based within each chain}; cross-check against \texttt{sequence} in \texttt{task.json}.
  \item Python (\texttt{numpy}, \texttt{scipy}, \texttt{biotite}) is available via \texttt{python} / \texttt{python3}. Work strictly inside \texttt{.} with zero internet access.
\end{itemize}

\smallskip
\textbf{STEERING MECHANICS} (64-bin distogram clauses + block-local rigid-core preservation):
\begin{itemize}[leftmargin=1.4em,itemsep=1pt,topsep=1.5pt,parsep=0pt]
  \item Each clause supplies a 64-bin log-likelihood curve \texttt{log\_w} over \texttt{d = di0["bin\_centers"]} (finite float32, \texttt{<= 0.0}, \texttt{max == 0.0}, values \texttt{< -50.0} clamped to \texttt{-50.0}), e.g.\ smooth quadratic flat-bottom over \texttt{[l, u]}:\\
  \hspace*{1.2em}{\scriptsize\texttt{log\_w = -0.5 * (np.maximum(0.0, l - d) + np.maximum(0.0, d - u)) ** 2 / (sigma ** 2)}}
  \item Pair distogram NLL: \texttt{n\_ij(w) = -logsumexp\_b(log p\_ij(b) + log\_w(b)) >= 0}.
  \item TTO minimizes the unweighted mean over all clauses (unit weight \texttt{1.0} each):
  \begin{itemize}[leftmargin=1.4em,itemsep=0.5pt,topsep=1pt,parsep=0pt]
    \item \texttt{"pair"} (\texttt{len(partners) == 1}): \texttt{n\_\{anchor, partner\}(w)} --- specific distance interval, contact, or separation between two tokens.
    \item \texttt{"exists"} (\texttt{len(partners) >= 1}): smooth-min (\texttt{beta = 4.0}) of \texttt{n\_\{anchor, j\}(w)} over \texttt{j in partners} --- satisfied when \texttt{anchor} matches \texttt{log\_w} with at least one token in \texttt{partners}.
    \item \texttt{"forall"} (\texttt{len(partners) >= 1}): \texttt{max\_\{j in partners\} n\_\{anchor, j\}(w)} --- requires \texttt{anchor} to satisfy \texttt{log\_w} against every token in \texttt{partners} simultaneously.
  \end{itemize}
  \item Support mask \texttt{M = M\_auto | M\_free} (untouched regions stay frozen automatically at \texttt{z\_pre}):
  \begin{itemize}[leftmargin=1.4em,itemsep=0.5pt,topsep=1pt,parsep=0pt]
    \item Inter-chain pairs unfreeze only their chain-pair block \texttt{(chain(anchor), chain(partner))}; mixing same-chain tokens into \texttt{partners} also unfreezes those intra-chain rows/cols.
    \item Intra-chain clauses and \texttt{free\_residues} each unfreeze the entire intra-chain row and column of every listed token inside its chain.
    \item Every other entry (intra-chain and untouched inter-chain blocks) stays frozen at \texttt{z\_pre} automatically; rely on the mask instead of adding core-anchoring clauses.
  \end{itemize}
\end{itemize}

\smallskip
\textbf{DESIGN PRINCIPLES:}
\begin{enumerate}[leftmargin=1.6em,itemsep=1.2pt,topsep=1.5pt,parsep=0pt]
  \item \textbf{Diagnose \texttt{X\_0} across three levels before choosing NO-OP vs edit}:
  \begin{itemize}[leftmargin=1.4em,itemsep=0.5pt,topsep=1pt,parsep=0pt]
    \item Inspect \texttt{x0.npz}, \texttt{di0.npz}, \texttt{b0.cif}, and \texttt{task.json} together with structural biology, ligand/cofactor chemistry, \texttt{pLDDT}, and \texttt{DI\_0}. Treat low-\texttt{pLDDT} regions or \texttt{X\_0} contacts contradicted by \texttt{DI\_0} as unplaced rather than confirmed.
    \item Check three levels together: (a) local pocket/motif contacts, (b) the global conformational or interface state requested by \texttt{u}, and (c) heavy-atom steric packing (inter-chain overlaps or wrong-state contacts). Emit a clean NO-OP (\texttt{\{"clauses": [], "free\_residues": []\}}) only when all three genuinely satisfy \texttt{u}.
  \end{itemize}
  \item \textbf{Match edit granularity to \texttt{u} and leave fine 3D details to the co-folding model}:
  \begin{itemize}[leftmargin=1.4em,itemsep=0.5pt,topsep=1pt,parsep=0pt]
    \item Across the full instruction spectrum, encode the coarse biological commitment that \texttt{u} determines:
    \begin{itemize}[leftmargin=1.4em,itemsep=0.5pt,topsep=1pt,parsep=0pt]
      \item \textbf{Explicit residue-indexed instructions}: encode the named contacts or exclusions directly with physically tolerant intervals.
      \item \textbf{Motif / pocket / coordination cues}: anchor the functional site, catalytic/metal/cofactor coordination, or ligand-pocket placement using \texttt{pair} where both tokens are fixed by chemistry, or \texttt{exists} over the biologically relevant candidate region where exact register is open.
      \item \textbf{High-level semantic instructions} (state switching, ligand-induced conformational change, domain motion, multi-chain assembly/recruitment): construct a \textbf{paired, directional edit} --- release wrong \texttt{X\_0} contacts or steric blockers (\texttt{forall}) \textbf{and}, whenever the target state forms a contact or interface (rather than a pure exclusion or open/released state), provide a plausible target/landing placement (\texttt{exists} over the biologically plausible pocket/interface patch, or \texttt{pair} where biology uniquely fixes both ends). For open/released states with no canonical new interface, pair releases with broad ensemble-compatible bounds rather than inventing arbitrary surface contacts.
    \end{itemize}
    \item Keep intervals physically tolerant so the co-folding model's \texttt{z -> diffusion decoder} resolves exact side-chain packing, exact register inside candidate regions, and exact local orientations/angles once the coarse biology is placed.
  \end{itemize}
  \item \textbf{Ground clauses biologically and minimize collateral unfreezing}:
  \begin{itemize}[leftmargin=1.4em,itemsep=0.5pt,topsep=1pt,parsep=0pt]
    \item Ground every clause in a specific biological role (functional contact, motif, pocket, complementary surface patch, or release of a measured \texttt{X\_0} contact/clash) rather than arbitrary geometric spacing landmarks.
    \item Keep intra-chain \texttt{partners} tight: each token in an intra-chain clause unfreezes its entire row and column inside that chain, while inter-chain \texttt{partners} only open the chain-pair block.
    \item Keep one clause per distinct biological driver: because every clause carries equal weight \texttt{1.0}, duplicate clauses dilute the key move.
  \end{itemize}
  \item \textbf{Scope \texttt{free\_residues} strictly to locally refolding segments}:
  \begin{itemize}[leftmargin=1.4em,itemsep=0.5pt,topsep=1pt,parsep=0pt]
    \item List in \texttt{free\_residues} only the local flexible hinge, linker, loop, or secondary-structure segment whose own internal backbone \textbf{bends, kinks, or unwinds} during the transition.
    \item Leave intact rigid domains that translate or rotate as units frozen automatically at \texttt{z\_pre} (\texttt{free\_residues: []} for pure rigid-body reorientation; swinging a folded domain only requires freeing its connecting hinge/linker).
  \end{itemize}
\end{enumerate}

\smallskip
\textbf{OUTPUT CONTRACT} --- save \texttt{edit.json} in \texttt{.}:\\
\hspace*{0.6em}{\scriptsize\texttt{\{}}\\[-1pt]
\hspace*{1.4em}{\scriptsize\texttt{"clauses": [}}\\[-1pt]
\hspace*{2.2em}{\scriptsize\texttt{\{"op": "pair"|"exists"|"forall",\allowbreak\ "anchor": 142,\allowbreak\ "partners": [0, 1, ...],\allowbreak\ "log\_w": [64 floats <= 0, max == 0]\}}}\\[-1pt]
\hspace*{1.4em}{\scriptsize\texttt{],}}\\[-1pt]
\hspace*{1.4em}{\scriptsize\texttt{"free\_residues": []}}\\[-1pt]
\hspace*{0.6em}{\scriptsize\texttt{\}}}

\smallskip
\textbf{COMPLETION CHECK} (verify in Python before replying \texttt{DONE} on its own line):
\begin{enumerate}[leftmargin=1.6em,itemsep=1pt,topsep=1.5pt,parsep=0pt]
  \item All token indices in \texttt{edit.json} are valid 0-based integers in \texttt{0..L-1} (cross-checked against \texttt{task.json} chain slices/sequences).
  \item Every \texttt{log\_w} has 64 finite floats \texttt{<= 0.0} with \texttt{max == 0.0}.
  \item Clauses specify compatible intervals on every shared pair, stay balanced across roles, and---when \texttt{u} requests a bound/closed/assembled target state (rather than a pure exclusion or open/released state)---include a target/landing commitment alongside any separation.
  \item \texttt{free\_residues} contains only locally refolding hinges/linkers/loops/segments (or is \texttt{[]}).
  \item \texttt{decision\_summary.json} is saved and consistent with \texttt{edit.json}.
\end{enumerate}

\smallskip
\textbf{SCIENTIFIC JUSTIFICATION \& ITERATIVE REFINEMENT:}
\begin{itemize}[leftmargin=1.4em,itemsep=1pt,topsep=1.5pt,parsep=0pt]
  \item Save your current best \texttt{edit.json} and \texttt{decision\_summary.json} early; after inspecting validation telemetry, revise both to resolve any biological gap, contradiction, or clause imbalance before replying \texttt{DONE} on its own line.
  \item \texttt{decision\_summary.json} schema:\\
  \hspace*{0.6em}{\scriptsize\texttt{\{"biological\_recognition": [\{"subject": "",\allowbreak\ "claim": "",\allowbreak\ "origin": "supplied\_metadata|\allowbreak inferred\_from\_input|\allowbreak remembered\_association|\allowbreak uncertain",\allowbreak\ "evidence": ""\}],}}\\[-1pt]
  \hspace*{1.2em}{\scriptsize\texttt{"selected\_hypothesis": \{"summary": "",\allowbreak\ "key\_contacts\_or\_moves": [],\allowbreak\ "evidence": []\},}}\\[-1pt]
  \hspace*{1.2em}{\scriptsize\texttt{"alternatives\_considered": [\{"description": "",\allowbreak\ "reason\_not\_selected": ""\}],}}\\[-1pt]
  \hspace*{1.2em}{\scriptsize\texttt{"uncertainties": []\}}}
  \item Tag each recognized family, domain, functional pocket/interface, ligand chemistry, or motif with its true \texttt{origin}, and distinguish measured \texttt{X\_0}/\texttt{DI\_0} values from hypothesized target interactions.
  \item Compare 1--3 plausible hypotheses (including keeping \texttt{X\_0}) against motifs, pocket geometry, global state, accessibility, and steric compatibility. Clearly separate (a) coarse contacts/moves constrained in \texttt{edit.json} from (b) fine-grained geometry left to the co-folding model; for open/released states, explain why no new interface is pinned, and for \texttt{NO-OP}, confirm local motifs, global state, and heavy-atom steric packing all passed.
\end{itemize}
\tcblower
\setlength{\parskip}{1.5pt}
\texttt{-{}-{}- CASE -{}-{}-}\\
\texttt{Case ID:} \pvar{case\_id} \texttt{| Length L=}\pvar{L}\\
\pvar{chain\_sequences}

\smallskip
\texttt{-{}-{}- STEERING INSTRUCTION u -{}-{}-}\\
\pvar{user\_prompt}

\smallskip
Inspect \texttt{x0.npz}, \texttt{di0.npz}, \texttt{b0.cif}, and \texttt{task.json} in \texttt{.} with Python first, then construct and self-verify \texttt{edit.json} and \texttt{decision\_summary.json} before replying \texttt{DONE} on its own line.
\end{promptbox}

\begin{promptbox}[fontupper=\fontsize{8pt}{9.6pt}\selectfont\raggedright, fontlower=\fontsize{8pt}{9.6pt}\selectfont\raggedright]{Instantiated case input example (GPCR: AA2AR, active state)}
\setlength{\parskip}{1.5pt}
{\scriptsize\emph{Appended to the global system prompt above with \mbox{\pvar{max\_turns}} $= 6$ (unsteered initial \molone input; zero identifier or mechanism hints).}}

\smallskip
\texttt{-{}-{}- CASE -{}-{}-}\\
\texttt{Case ID: case\_2fbdff639c | Length L=291}\\
\texttt{>Chain\_A (protein, n\_tokens=291, slice=[0:291])}\\
{\scriptsize\ttfamily MPIMGSSVYI\allowbreak TVELAIAVLA\allowbreak ILGNVLVCWA\allowbreak VWLNSNLQNV\allowbreak TNYFVVSLAA\allowbreak ADIAVGVLAI\allowbreak PFAITISTGF\allowbreak CAACHGCLFI\allowbreak ACFVLVLTQS\allowbreak SIFSLLAIAI\allowbreak DRYIAIRIPL\allowbreak RYNGLVTGTR\allowbreak AKGIIAICWV\allowbreak LSFAIGLTPM\allowbreak LGWNNCGQPK\allowbreak EGKNHSQGCG\allowbreak EGQVACLFED\allowbreak VVPMNYMVYF\allowbreak NFFACVLVPL\allowbreak LLMLGVYLRI\allowbreak FLAARRQLKQ\allowbreak MESQPLPGER\allowbreak ARSTLQKEVH\allowbreak AAKSLAIIVG\allowbreak LFALCWLPLH\allowbreak IINCFTFFCP\allowbreak DCSHAPLWLM\allowbreak YLAIVLSHTN\allowbreak SVVNPFIYAY\allowbreak R}

\smallskip
\texttt{-{}-{}- STEERING INSTRUCTION u -{}-{}-}\\
Adopt the active GPCR conformation.

\smallskip
Inspect \texttt{x0.npz}, \texttt{di0.npz}, \texttt{b0.cif}, and \texttt{task.json} in \texttt{.} with Python first, then construct and self-verify \texttt{edit.json} and \texttt{decision\_summary.json} before replying \texttt{DONE} on its own line.
\end{promptbox}

\FloatBarrier

\end{document}